\documentclass[fleqn,usenatbib]{mnras}

\usepackage{newtxtext,newtxmath}

\usepackage[T1]{fontenc}

\DeclareRobustCommand{\VAN}[3]{#2}
\let\VANthebibliography\thebibliography
\def\thebibliography{\DeclareRobustCommand{\VAN}[3]{##3}\VANthebibliography}

\usepackage{graphicx}	
\usepackage{amsmath}	

\title[Dusty filamentary structures]{Dusty filamentary structures and the millimeter excess emission at the Crab Nebula. }

\author[A. García-Pérez et al. ]{Alejandro García-Pérez $^{1}$ \thanks{E-mail: alexgp@inaoep.mx (INAOE)},
Abraham Luna $^{1}$, Sergio Martínez-González $^{1}$, 
Raúl Naranjo-Romero$^{1}$,\newauthor
Manuel Zamora-Áviles$^{1}$ $^{2}$,  
Luis Andrés Hernández-Cruz$^{1}$, 
Alessia Ritacco $^{3}$, 
Juan Macías-Pérez $^{3}$, \newauthor
Enrique Omar Serrano-Bernal $^{1}$ and Marcial Becerril-Tapia$^{4}$
\\
$^{1}$Instituto Nacional de Astrofísica, Óptica y Electrónica. Luis E. Erro 1, 72840 Tonantzintla, Puebla, México. \\
$^{2}$Secretaría de Ciencia, Humanidades, Tecnología e Innovación (SECIHTI), Av. Insurgentes Sur 1582, 03940, Ciudad de México, México \\
$^{3}$Université Grenoble Alpes, CNRS, LPSC-IN2P3, Grenoble, France. \\
$^{4}$Cardiff University, Department of Physics and Astronomy, School of Physical, Chemical and Environmental Sciences, Cardiff, Wales, UK. \\ 
}

\date{Accepted XXX. Received YYY; in original form 27/Oct/2023}

\pubyear{2024}

\begin{document}
\label{firstpage}
\pagerange{\pageref{firstpage}--\pageref{lastpage}}
    \maketitle

\begin{abstract}
We present a multi-wavelength polarimetric analysis of the Crab Nebula, focusing on the central dusty filamentary structures, the millimeter excess emission, and the Pulsar Wind Nebula (PWN), using polarimetric observational data from near-infrared to millimeter wavelengths, from the Guillermo Haro Astrophysical Observatory (OAGH) at 1.633~$\mathrm{\mu m}$,  the Stratospheric Observatory for Infrared Astronomy (SOFIA) at 89 and 154~$\mathrm{\mu m}$, and the IRAM 30-meter radiotelescope at 2.0 mm. The James Webb Space Telescope (JWST) data at 1.62 and 4.8~$\mathrm{\mu m}$  were useful for performing an analysis of the PWN, and we used the Chandra X-ray maps to compare the X-ray and the millimeter excess. We analyzed the observational data, estimated the synchrotron emission and subtracted it from the observational maps, and analyzed the polarization related to the dust and the millimeter excess at 2.0 mm. The polarimetric results at near-infrared wavelengths reveal the hourglass-like structure of the PWN and the synchrotron bay structure. The dust analysis shows that the carbon-based grain mass is $\sim \mathrm{0.0094~M_{\odot}}$. The silica-based grain mass is $\sim \mathrm{0.0036~M_{\odot}}$, and the dust temperatures rise from $\sim 37.08$ to $\sim 120$ K, with a total dust mass of $\mathrm{0.0130~M_{\odot}}$. The millimeter excess emission and its polarization extension support the hypothesis of two synchrotron emission components, and the spatial distribution of the dust is consistent with the PWN exerting pressure.

\end{abstract}




\section{Introduction}
\label{sec:introduction}
Dust present in the actual interstellar medium (ISM) could be produced via the efficient condensation of dust species in the aftermath of core-collapse supernovae (CCSNe) \citep{DeLooze_2019MNRAS.488..164D, Morgan_Edmunds_2003MNRAS.343..427M}. These processes could be occurring in many Supernova Remnants (SNRs), and their contribution remains unknown. It is possible to detect the presence of dust via the thermal emission of filamentary structures, observed at mid-infrared wavelengths, or by scattering processes that can be observed at visible and near-infrared wavelengths \citep{HST_M1_2026ApJ...997...81B,Temim_spitzer_2006AJ....132.1610T, Temim_2012ApJ...753...72T, Temim_2024ApJ...968L..18T, DeLooze_2019MNRAS.488..164D, Chastenet_2022MNRAS.516.4229C}. These emission or scattering processes produce polarization, providing information that is essential to the analysis of the possible interaction of the dust structures with the SNR' inner dynamics, such as the interaction between these structures and the magnetic field, or the possible radiative torques that could be present in the medium, related to the grain species present in the SNR and the Carbon/Silicate ratio (C/S) \citep{Lazarian_2019ApJ...883..122L, DeLooze_2019MNRAS.488..164D, Kothes2017, Temim_2012ApJ...753...72T, Chastenet_2022MNRAS.516.4229C}.

The Crab Nebula (M1, Messier 1) is the closest SNR to Earth, at a distance of approximately 2 Kpc \citep{Trimble_1968AJ.....73..535T}, and represents a valuable opportunity to understand the current dust formation processes and their influence on the ISM. It is theorized that the Crab is a remnant of a type II-P core-collapse supernova or electron-capture supernova from an 8-11 $\mathrm{M_{\odot}}$ progenitor star \citep{MacAlpine_2008, Smith_10.1093/mnras/stt1004, Temim_2024ApJ...968L..18T}, which exploded in 1054 AD and is one of the brightest radio sources in the sky. The Crab Nebula is used for the calibration of some radio-instrumentation experiments focused on Cosmic Microwave Background (CMB) studies \citep{Ritacco_2018A&A...616A..35R} for both total and polarized flux, and is one of the best-studied objects in the sky, leading to an understanding of the multiple emission processes related to various physical phenomena. The latest near- and mid-infrared observations performed by the JWST show the synchrotron emission, the PWN extension, and dusty filamentary structures in the inner regions of the nebula , and those observations are comparable to the latest Hubble Space Telescope (HST) and the historical Spitzer Space Telescope Observations \citep{Temim_spitzer_2006AJ....132.1610T, Temim_2012ApJ...753...72T,Temim_2024ApJ...968L..18T, HST_M1_2026ApJ...997...81B}. Its Spectral Energy Distribution (SED) reveals that the dominant emission process is synchrotron radiation, present at every wavelength, with a power-law emission behavior. Dust has a significant contribution; as well, such emission is located at mid-infrared wavelengths, where it is modeled as the emission from a Modified Black Body (MBB) for both hot and cold dust populations. Finally, there is a millimeter excess emission present at sub-millimeter (sub-mm) and millimeter wavelengths that cannot be fully explained by the power-law synchrotron emission \citep{DeLooze_2019MNRAS.488..164D}. The formation of dust within its inner structures can be related to Rayleigh-Taylor instabilities, which provide an explanation for the filamentary structures at the center of the nebula, near the torus. Some filamentary structures within the nebula follow the morphological evolution exposed by \citet{Blondin_2017}, and they are theoretically produced by the interaction of the shocked pulsar wind with the shell of the SNR.

\begin{figure*}
    \begin{center}
        \includegraphics[width=1.0\linewidth]{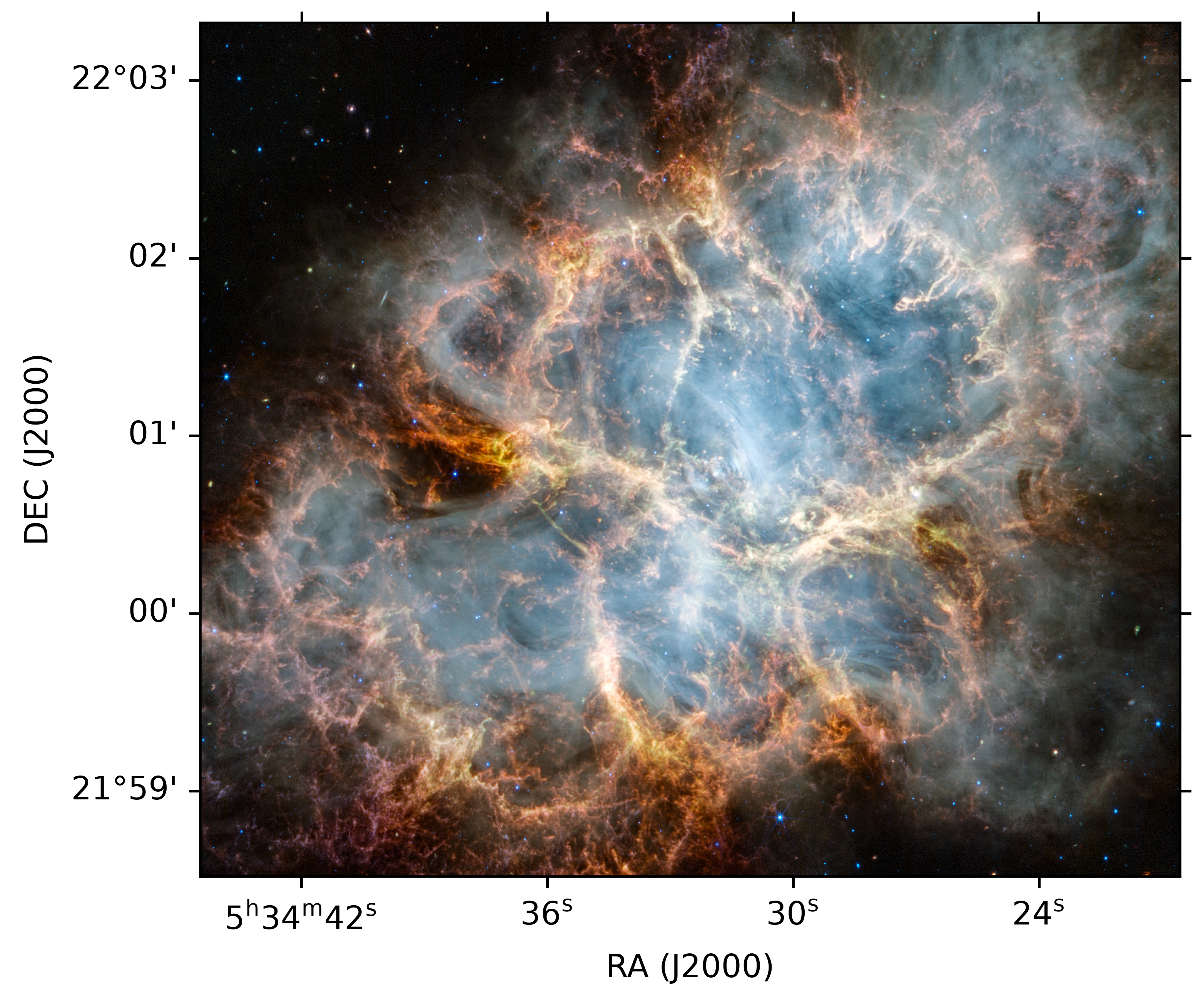}
   \caption{The M1 SNR, a.k.a. the Crab Nebula, observed by JWST. This colored image shows the synchrotron emission (blue and white) as a cloud that surrounds the dusty filamentary structures (yellow).  A full explanation of this image is given by \citet{Temim_2024ApJ...968L..18T}.}
    \end{center}
	
   \label{fig:the_crab}
\end{figure*}

The study of polarized emission and the related physical parameters helps us understand the composition of the Crab Nebula. Synchrotron emission has a strong contribution to the polarization fractions retrieved from the Crab Nebula and indicates the influence of the magnetic field surrounding the nebula. \citet{Chastenet_2022MNRAS.516.4229C} presented an initial synchrotron emission subtraction, following the SED reported by \citet{DeLooze_2019MNRAS.488..164D}. Using the same methodology, by analyzing the results at the Herschel FWHM and pixel size ($\sim 36$ arcsec and $\sim 14$ arcsec, respectively), they retrieved an initial polarization fraction and angle estimation for the inner regions of the Crab Nebula, focusing on three filamentary structures near the pulsar that have strong emission at mid-infrared wavelengths, indicating that these structures have high dust density. Their proposed SED indicates that the predominant dust species are amorphous-carbonaceous (a-C) grains. Although the presence of silicate-based dust grains cannot be ruled out, the C/O ratio remains above one, indicating that the Crab Nebula is carbon-rich \citep{DeLooze_2019MNRAS.488..164D}. \citet{Chastenet_2022MNRAS.516.4229C} discuss the topic of dust grain species; their analysis of the polarization fraction and angle provides initial insight into grain alignment behavior, focusing on the hypothesis that only silicate-type grains contribute effectively to the polarized emission. 

To improve upon this analysis, we propose an alternative approach. Following the SED reported by \citet{DeLooze_2019MNRAS.488..164D}, the contribution of the synchrotron emission at near-infrared wavelengths is nearly 99\%, which presents an opportunity to improve the analysis due to the lack of excess emission in these bands. OAGH/POLICAN near-infrared polarimetric data reveal the same extended structure found with the JWST, particularly in the H-band ($\mathrm{1.633 \mu m}$). The synchrotron PWN is similar to what is observed with the F162M and F480M JWST/NIRCam broadband filters, where the emission is dominated by synchrotron emission with only a small contribution of Fe II ($1.644 \mu m$) and Si I ($1.645 \mu m$) lines \citep{Temim_2024ApJ...968L..18T}.

In this paper, we present a polarimetric analysis of the Crab Nebula, focusing on the dusty filamentary structures and the millimeter excess emission. To retrieve the spatial distribution of Fe II and Si I line emissions, subtract them from the F162M and H-band data, and compute the spectral index and expected synchrotron emission, we estimated the Fe II and Si I line emission using the OAGH's Fe II-Si I and H-continuum (Hcont) narrow-band filters. To compute the synchrotron spectral index, we performed an estimation using the JWST NIRCam near-infrared data at 1.62 and 4.8~$\mathrm{\mu m}$. With the synchrotron spectral index we produced expected synchrotron emission maps, and subtracted them from the SOFIA/HAWC+ mid-infrared data at 89~$\mathrm{\mu m}$ and 154~$\mathrm{\mu m}$, and from the IRAM/NIKA-I millimeter data at 2.0 mm, respectively. We use the H-band POLICAN data to perform the subtraction of the synchrotron polarized fraction and angle from the 89~$\mathrm{\mu m}$, 154~$\mathrm{\mu m}$, and 2.0 mm data, allowing us to retrieve the polarization values related to the dust within the filamentary structures and the millimeter excess emission. To recover the synchrotron  Stokes parameters and polarization fraction, OAGH/POLICAN data are fundamental for our analysis; besides the 2.0~mm IRAM/NIKA data, there's no emission excess reported at near-infrared wavelengths; the emission at H-band is dominated by synchrotron \citep{Temim_2024ApJ...968L..18T}. Finally, to compare with the millimeter excess emission model, we retrieve the Chandra X-ray torus map to analyze the extension of the millimeter excess emission. Figure \ref{fig:the_crab} shows a composite image, built using the JWST observational data. This image was retrieved from the NASA Science JWST website \footnote{https://science.nasa.gov/asset/webb/crab-nebula-nircam-and-miri-image/}, we adapted the field to an accurate spatial coordinate system for visualization purposes. Here, it is possible to see the location of the extended PWN structure and the filamentary structures.

Section \ref{sec:obs_and_data} describes all the observational data analyzed in this research, the considerations that must be taken into account to manage the flux, the polarimetric estimation, the stellar emission, the Fe II and the Si I line emissions, and the way to perform an effective multiwaveband analysis. Section \ref{sec:total-flux} presents the total-flux density analysis and the reconstruction of the SED for the emission, its considerations, and the multiple emission components. Section \ref{sec:sync_subs} abounds in the synchrotron spectral index calculation, and the generation of the spectral index, the synchrotron expected emission maps, and the subtraction procedure from the SOFIA/HAWC+ and IRAM/NIKA-I data. Section \ref{sec:pol_analysis} exposes the analysis performed over all the polarimetric data, showing the considerations taken for the synchrotron subtraction over the I, Q, and U Stokes parameters, and the polarization results for the 89~$\mathrm{\mu m}$, 154~$\mathrm{\mu m}$, and 2.0 mm maps after the subtraction. Section \ref{sec:dust_estimation} presents the considerations taken to retrieve the dust mass estimation of Silica-based and Carbon-based dust grains within the regions of the Nebula, and its results. Section \ref{sec:discusion} presents  t he PWN and the near-infrared polarization, the dust masses and distribution along the filamentary structures, and the millimeter excess emission results, and addresses the discussion about the different physical processes within the Crab's emission and the polarimetric results. Finally, Section \ref{sec:conclusions} presents the conclusions of this research and the future work.


\section{Observations and Data}
\label{sec:obs_and_data}

\subsection{Observations}
\label{subsec:Obs} 

The Crab Nebula was observed using the OAGH facilities, located in Sonora, Mexico, on multiple observational campaigns since February 18, 2018. The observatory facility has a 2.1-m Ritchey-Chr\'etien telescope, and one of the main instruments is the Cananea Near-infrared Camera (CANICA). CANICA contains a $1024 \times\ 1024$ element HgCdTe detector, which is sensitive to near-infrared radiation between 0.85 and 2.4~$\mathrm{\mu m}$, and has a system that contains the H-band broadband filter ($\mathrm{\lambda = 1.633~\mu m}$, $\mathrm{\Delta \lambda = 0.296~\mathrm{\mu m}}$), and the Fe II-Si I ($\mathrm{\lambda = 1.641~\mathrm{\mu m}}$, $\mathrm{\Delta \lambda = 0.03~\mathrm{\mu m}}$), and Hcont ($\mathrm{\lambda = 1.572~\mathrm{\mu m}}$ , $\mathrm{\Delta \lambda = 0.02~\mathrm{\mu m}}$) narrow-band filters. An internal 2:1 focal reducer provides a plate scale of 0.32 arcsec/pixel and a FoV of around $5 \times 5$ arcmin \citep{Carrasco_2017RMxAA..53..497C, Devaraj_2018PASP..130e5001D}. POLICAN, the 2.1~m telescope near-infrared single-beam polarimetric module, consists of a rotating half-wave plate (HWP) and a wire-grid linear polarizer placed in front of CANICA. To measure linear polarization, the HWP is rotated through 4 position angles ($0^{\circ},22.5^{\circ},45^{\circ},67.5^{\circ}$) to complete one set of four images. Several sets of dithered images are obtained to calculate and subtract the sky emission, thereby computing the Stokes Parameters later. Equation \ref{eq:stokes_polican} shows the standard equations used to calculate Stokes parameters from the POLICAN observational data. \citet{Devaraj_2018PASP..130e5002D} describes in detail the main features of POLICAN and the standard observation methods. 

\begin{equation}
\begin{matrix}
    I = ({I_{0} + I_{22.5} + I_{45} + I_{67.5}}) / {2},  \\
    \\
    Q = I_0 - I_{45},  \ \ \ \ \ \ \ \ \ \ \ \ \ \ \ \ \ \ \ \ \  \ \ \ \ \ \\
    \\
    U = I_{22.5} - I_{67.5}.   \ \ \ \ \ \ \ \ \ \ \ \ \ \ \ \ \ \ \ \
\end{matrix}
\label{eq:stokes_polican}
\end{equation}

Reported in the POLICAN's user manual \footnote{https://inaoe.repositorioinstitucional.mx/jspui/handle/1009/2284}, the data reduction consists of two stages : First, standard corrections such as flat fielding, dark current, and background subtraction are performed. Next, the images are stacked and aligned to a common coordinate system; several {\sc IRAF} packages were used to develop such routines. In the second stage, the Stokes parameters $I$, $Q$, and $U$ are calculated and later corrected to eliminate instrumental polarization, such as the HWP offset angle ($\theta_{off}$) and the intrinsic degree of polarization ($P_{inst}$). Finally, the polarization angle, polarization fraction, total intensity, polarized intensity, and error maps are computed using {\sc Python} software packages \footnote{https://github.com/alexgp-prog/POLICAN}. Equation \ref{eq:polican_eq} summarizes the expressions used to compute the polarization fraction ($P\%$), angle ($\theta_P$), and intensity values from the observed images. The error estimation expressions for polarization fraction ($\sigma_P$) and angle ($\sigma_\theta$) are shown in Equation \ref{eq:polican_eq_errors}. The maximum errors in P$\%$ and $\theta_P$ are 12$\%$ and $10^{\circ}$, respectively. 

\begin{equation}
\begin{matrix}
    q = {Q}/{I}, u = {U}/{I}, \\
    \\
    P \% = 100\sqrt{q^{2} + u^{2}},  \ \  \ \ \theta_P = 0.5 \arctan ({u} / {q}), \\
    \\
    I_{pol} = \sqrt{Q^2 + U^2}.
    \label{eq:polican_eq}
\end{matrix}
\end{equation}

\begin{equation}
\begin{matrix}

    \sigma_P = \frac{100^2}{P\%} \sqrt{Q^2 \times \sigma_Q + U^2 \times \sigma_U^2}, \\
    \\
        \sigma_\theta = 28.65 \left(\frac{\sigma_P}{P\%}\right).
    \label{eq:polican_eq_errors}
\end{matrix}
\end{equation}

The weather conditions of the observations were good, as indicated by the seeing estimation, giving a $\mathrm{FWHM \sim 1.0}$ arcsec value. During the observations, we used the standard "on and off scheme" \citep{Devaraj_2018PASP..130e5002D}, in which eighteen dithered sets of images were obtained with an exposure time of 60 seconds per frame. This results in a total integration time of 2400 seconds on the source. 

\subsection{Ancillary Data}
\label{subsec:ancillary}

The mid-infrared ancillary data at $89~\mu m $ was obtained from observations performed by the SOFIA/HAWC+ polarimeter (FWHM $\sim 7.8$ arcseconds) \citep{SOFIA_art1_2018JAI.....740011T, SOFIA_art2_doi:10.1142/S2251171718400081} in 2018 September (Proposal ID: 06\_0193; PI: Ilse De Looze), and these data were previously used to perform an initial polarimetric analysis over the dusty filamentary structures \citep{Chastenet_2022MNRAS.516.4229C}. We revisited these data to retrieve the polarimetric information related to the dust thermal emission within the filamentary structures. The data were processed with the \textsc{HAWC\_DRP} pipeline, version 3.2.0, to Level 4, as described by the HAWC+ DRP User's Manual \footnote{https://sofia-usra.github.io/sofia\_redux/manuals/hawc/users/users.html}.

The data at 2.0 mm was obtained from the IRAM/NIKA-I millimeter camera (FWHM $\sim 18$ arcseconds) in February 2015 \citep{NIKA_art1_2014A&A...569A...9C, NIKA_art2_2013A&A...551L..12C, NIKA_art3_2012JInst...7.7014B, NIKA_art4_2011ApJS..194...24M, NIKA_art5_2010A&A...521A..29M}. Analyzed by \citet{Ritacco_2018A&A...616A..35R}, it shows extended emission related to the PWN and the polarization fraction at millimeter wavelengths. \citet{NIKAPOL_art1_2017A&A...599A..34R} provides a more detailed description of the IRAM/NIKA-I polarimetric setup, calibration, and the performance expected for this dual-band camera given its characteristics. 

\begin{figure*}
    \centering 
    \includegraphics[width=0.95\linewidth]{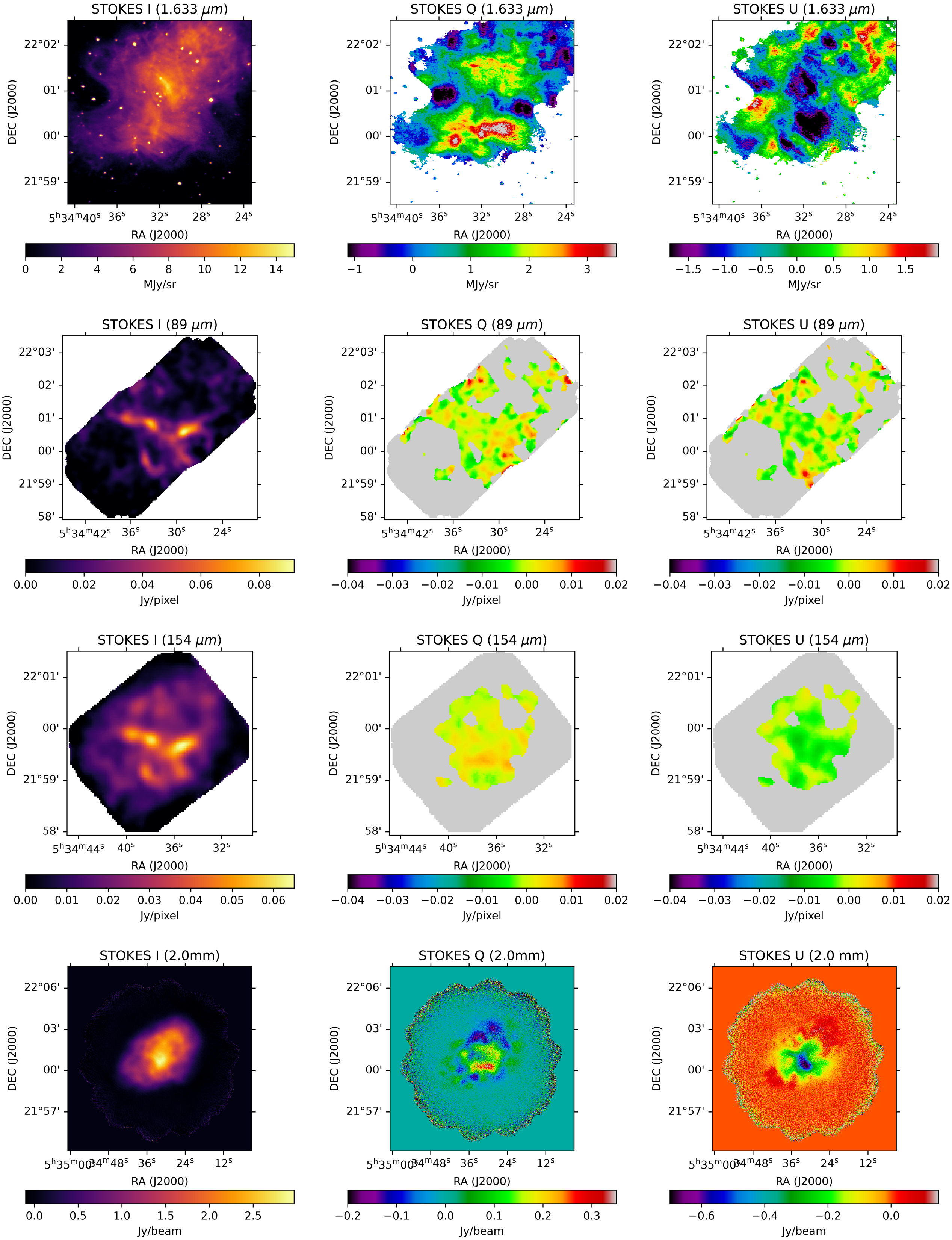}
    \caption{Stokes I, Q, and U parameters of the polarized emission from the OAGH/POLICAN (top), SOFIA/HAWC+ (center), and IRAM/NIKA-I (bottom) observations at native resolution. The Q and U maps from SOFIA/HAWC+ highlight the region where $I/\sigma_I \ge 3$ for visualization purposes. The units for each dataset are in their original reported units.}
    \label{fig:all_display}
\end{figure*}

\begin{figure*}
    \centering
    \includegraphics[width=\linewidth]{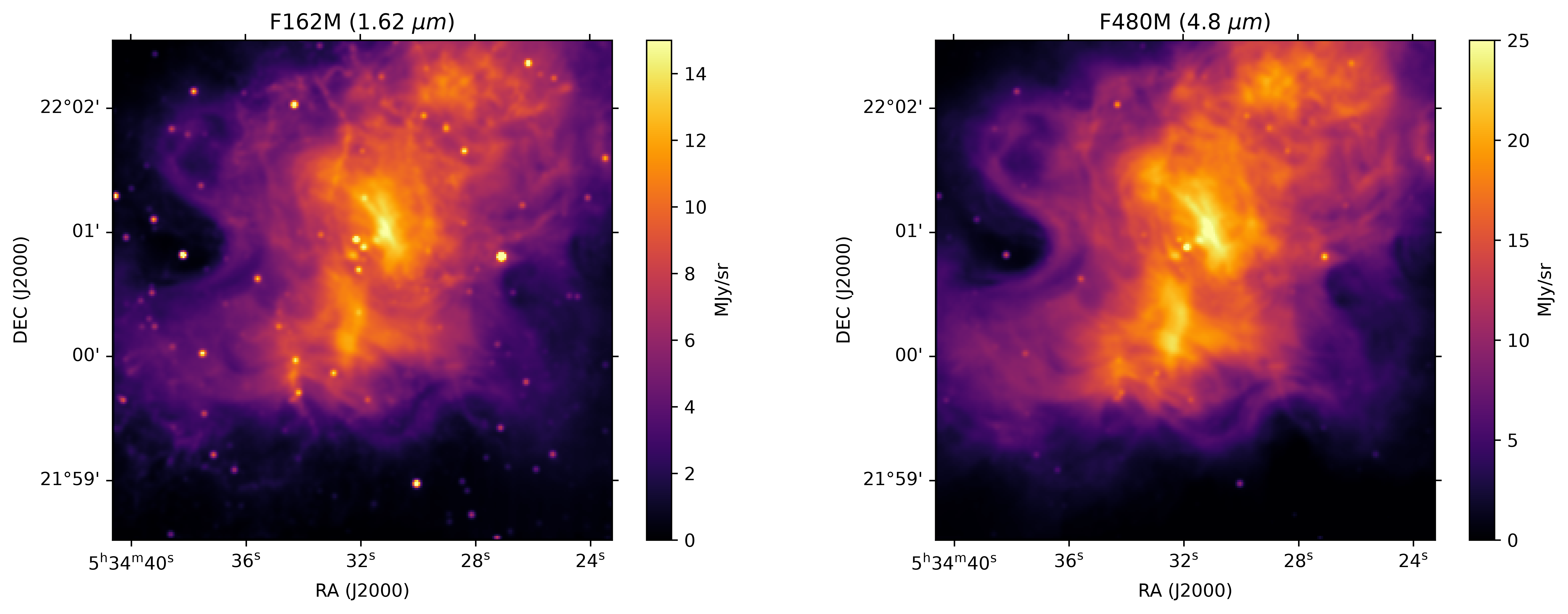}
    \caption{The JWST/NIRCam F162M (left) and F480M (right) observational results. Both images show the shape of the extended synchrotron PWN. While in the F162M image there is a small contribution from the Fe II and the Si I lines, the F480M image is synchrotron-dominated. Both images are convolved to the OAGH/POLICAN's FWHM for visualization and analysis processes.}
    \label{fig:all_jwst_display}
\end{figure*}

\begin{figure*}
	\centering
	\includegraphics[width=\linewidth]{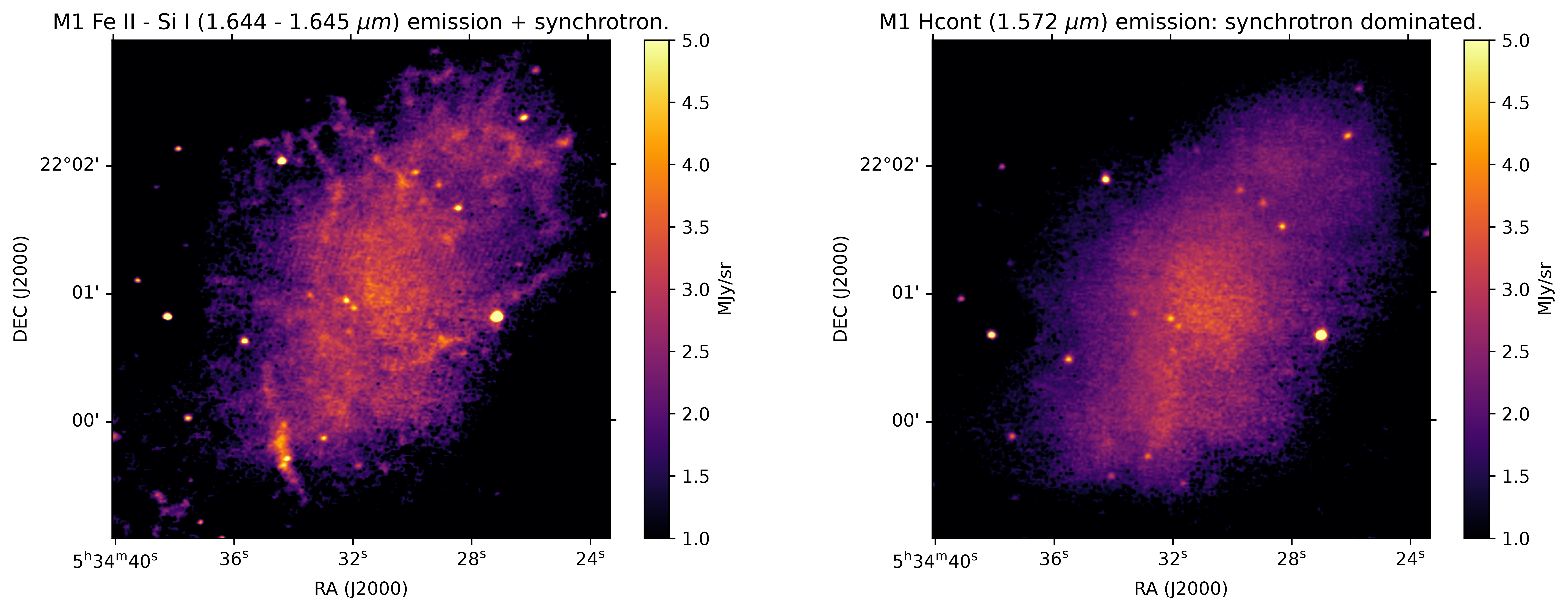}
	\caption{The Fe II-Si I (left) and Hcont (right) observational results. The Fe II-Si I image shows the extension of the filamentary structures and the synchrotron continuum contribution. The Hcont image shows only the PWN synchrotron emission.}
	\label{fig:feii_hc}
\end{figure*}

Both datasets are useful for retrieving the Stokes parameters of the linearly polarized emission, which contain information about synchrotron and dust emission. Even with the emission excess, the dominant emission process is synchrotron at millimeter wavelengths \citep{DeLooze_2019MNRAS.488..164D}. It is necessary to compute the spectral index distribution of synchrotron emission \citep{Temim_2012ApJ...753...72T, Temim_2024ApJ...968L..18T, DeLooze_2019MNRAS.488..164D}, which gives us an adequate estimation of the distribution of synchrotron in the extended structure of the nebula. For this task, we worked with the JWST/NIRCam near-infrared observations, observed in General Observer Cycle 1 under Program 1714 (PI: Temim) \citep{Temim_2024ApJ...968L..18T}, using the F162M (1.62~$\mathrm{\mu m}$) and the F480M (4.8~$\mathrm{\mu m}$) data, and produced an estimation of the synchrotron emission at 89, 154~$\mathrm{\mu m}$, and 2.0 mm. Table \ref{tab:obs_char} shows the individual characteristics for each observational dataset and the expected emission processes at each waveband. Figure \ref{fig:all_display} shows the Stokes I, Q, and U from the OAGH/POLICAN, SOFIA/HAWC+, and NIKA/IRAM-I observational data at native resolution and the full extension of the observations. Figure \ref{fig:all_jwst_display} shows the F162M and F480M, and Figure \ref{fig:feii_hc} shows the Fe II-Si I, and Hcont observational data from the JWST/NIRCam and OAGH/POLICAN, respectively. 

Equation \ref{eq:polican_eq} are the expressions used to compute the initial polarization estimation for the OAGH/POLICAN and are useful for the polarization calculation for the SOFIA/HAWC+, and IRAM/NIKA-I images. However, in Section \ref{sec:pmas} we expose an alternative strategy for the polarimetric data analysis, keeping consistency with the previous polarization estimation values retrieved before by \citet{Chastenet_2022MNRAS.516.4229C}. 

\begin{table*}
    \caption{Summary of the observational characteristics and emission process.}    
	\label{tab:obs_char}
	\begin{tabular}{llllll} 
		\hline
        \hline
		  \textbf{Telescope/Instrument} & \textbf{Observation date} &\textbf{Filter} & \textbf{Wavelength ($\mathrm{\mu m}$)} & \textbf{FWHM (arcsec)} & \textbf{Dominant Emission Components} \\
		\hline
        \hline
        OAGH/POLICAN & February 2018& H-band & 1.633 & 1.0& [Fe II] 1.644, [Si I] 1.645, Synchrotron.\\
                     & November 2025& Fe II-Si I & 1.641 & 1.0& [Fe II] 1.644 and [Si I] 1.645, Synchrotron.\\
                     & November 2025& Hcont (narrow)  & 1.572 & 1.0& Synchrotron.\\
        \hline
		  JWST/NIRCam & October 2022 &F162M & 1.626 & 0.055& [Fe II] 1.644, [Si I] 1.645, Synchrotron.\\
		   &October 2022& F480M  & 4.834 & 0.164 & Synchrotron.\\
        \hline
        SOFIA/HAWC+ &Septembre 2018& C-band & 89.0 & 7.8 & Dust emission, synchrotron. \\
         &Septembre 2018& D-band & 154.0 & 13.6 & Dust emission, synchrotron. \\
        
        \hline
        IRAM/NIKA-I &February 2015& 2.0 mm & 2000 & 18 & Synchrotron, Millimeter excess emission. \\
		\hline
	\end{tabular}
\end{table*}

\begin{figure*}
    \centering
    \includegraphics[width=1.0\linewidth]{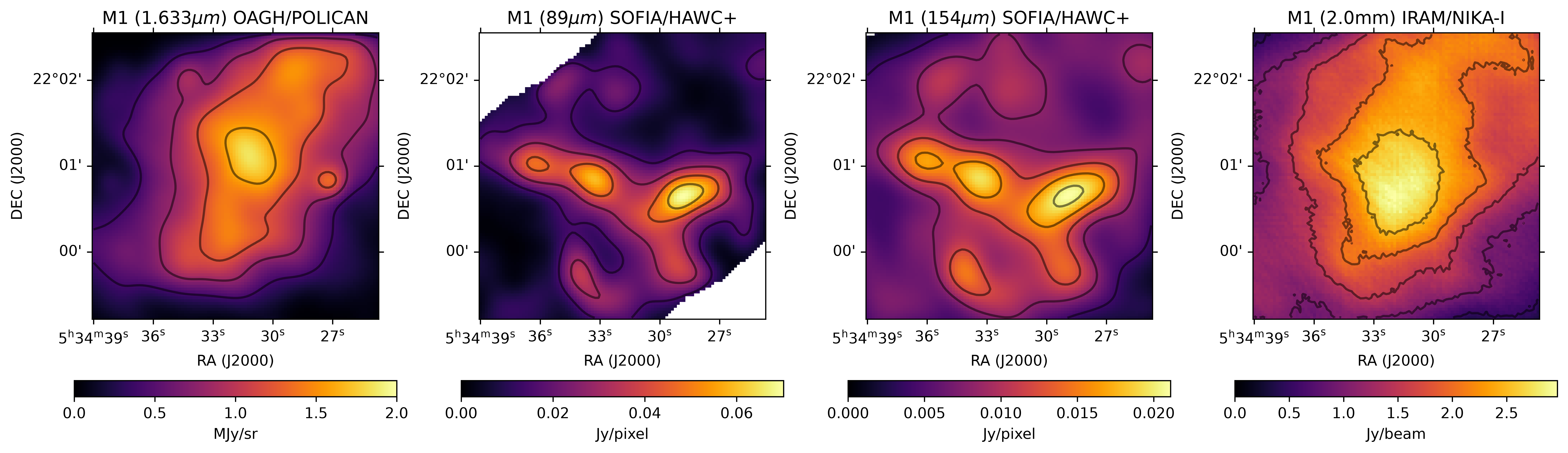}
    \caption{Stokes I for the observational data from OAGH/POLICAN (left), SOFIA/HAWC+ (middle-left and middle-right), and IRAM/NIKA-I (right). The data at 1.633, 89, and 154 $\mathrm{\mu m}$ are convolved to the IRAM/NIKA-I FWHM. The contours are just for visualization purposes, emphasizing the extended emission features of each image. The three filamentary structures are visible in the 89 and 154~$\mathrm{\mu m}$ observational data, which we can analyze separately.}
    \label{fig:all_conv_display}
\end{figure*}

\subsection{Considerations for the analysis.}

\subsubsection{Image preparation.}
\label{sec:imprep}
Due to the multi-waveband analysis, it is necessary to perform a convolution using the largest FWHM to make an adequate comparison between the OAGH/POLICAN, JWST/NIRCam, SOFIA/HAWC+, and IRAM/NIKA-I data. For this task, the \textsc{Python} library \textsc{MPDAF} \footnote{https://mpdaf.readthedocs.io/en/latest/} is used to perform an adequate alignment and convolution process \citep{MPDAF_2017arXiv171003554P}. We performed a convolution using a simple 2D Gaussian kernel, and the $\mathrm{FWHM_K}$ of the kernel can be described as the quadratic subtraction between a bigger and smaller FWHM. The $\mathrm{FWHM_K}$ is computed by the expression in Equation \ref{eq:fwhm_conv}, where $\mathrm{FWHM_{b}}$ is the bigger one and $\mathrm{FWHM_{s}}$ is the smaller one. The \textsc{MPDAF} methods used for this task were \textsc{FFTCONVOLVE\_GAUSS} to perform a convolution with a 2D Gaussian Kernel, and \textsc{ALIGN\_WITH\_IMAGE}, which re-aligns the convolved image and regrids it to the pixel size of the reference image. The analyzed observational datasets (OAGH, JWST, SOFIA, and IRAM), as shown in Table \ref{tab:obs_char}, have different FWHM, implying that, for a proper comparison between them, it is necessary to convolve to a common FWHM. All the data were convolved to the IRAM/NIKA-I FWHM ($\mathrm{FWHM} \sim18$ arcsec) and regridded to its pixel size (2 arcsec), shown in Figure \ref{fig:all_conv_display}. 

\begin{equation}
    \mathrm{FWHM_{K} = \sqrt{FWHM_b^2 - FWHM_s^2}}
\label{eq:fwhm_conv}
\end{equation}

\subsubsection{Subtraction of the stellar sources, the Fe II and Si I emission.}

\begin{figure}
	\centering
	\includegraphics[width=\linewidth]{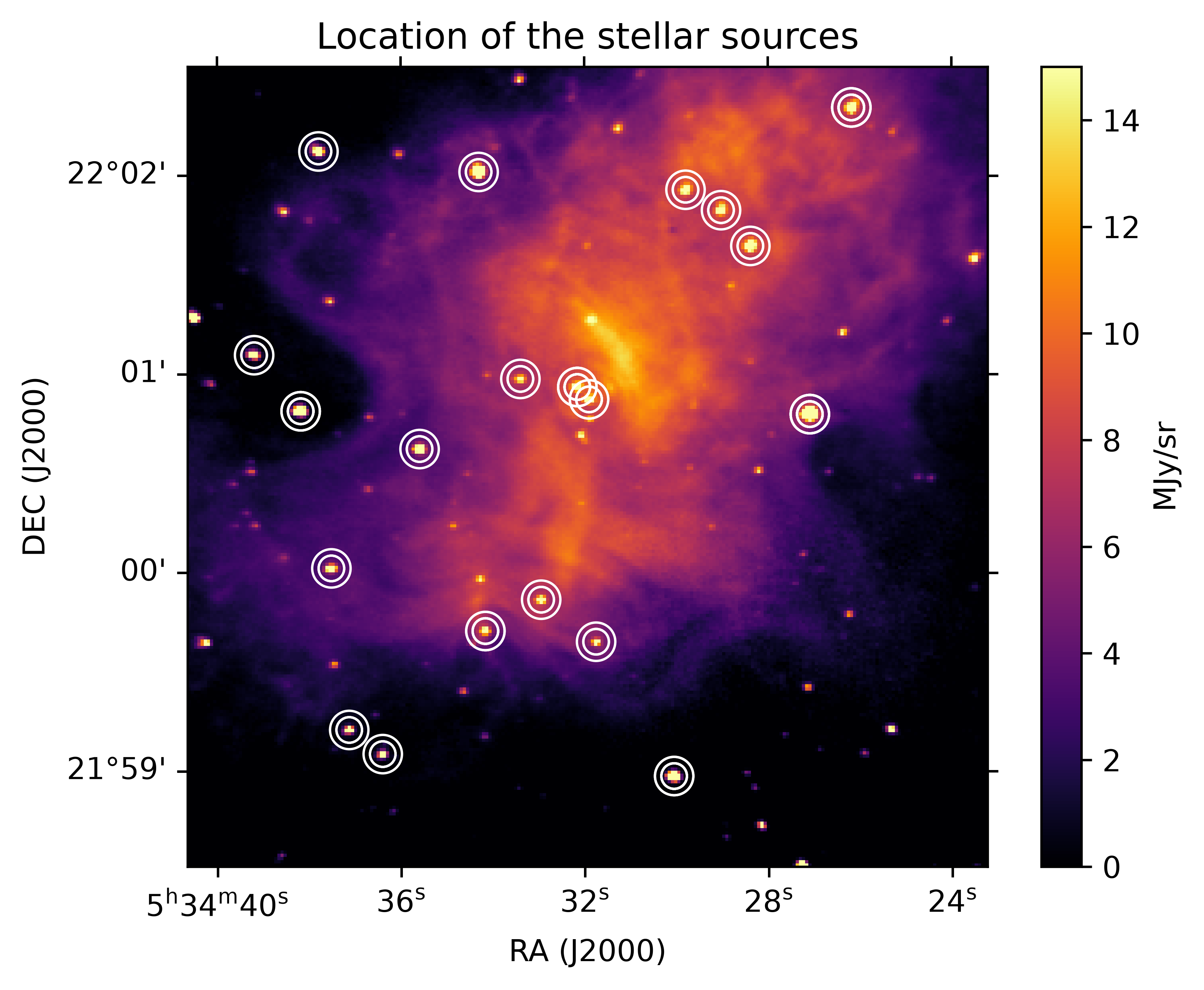}
	\caption{Location of the stellar sources detected with an S/N value above an established threshold. The apertures and sky rings are centered on the centroid of each source. The calculated mean value of each sky ring is used to estimate the extended emission value near each stellar source. }
	\label{fig:loc_stellar}
\end{figure}

Before analyzing the near-infrared maps, it is necessary to manage the brightest stellar sources, the Fe II, and the Si I emissions, due to the possible errors that could be introduced into the estimation of the index for the extended emission of the Nebula. Related to the stellar source subtraction, a task using the Astropy \footnote{https://www.astropy.org/}, Photutils \footnote{https://photutils.readthedocs.io/en/stable/}, and Scipy \footnote{https://scipy.org/es/} \textsc{python} libraries was developed to remove the brightest stellar components from the images. We applied an signal-to-noise (S/N) cut to the data to retain only stellar information. Then, a 2D Gaussian fitting task was used to find the centroid of every stellar source. Finally, we defined an aperture and a skyring area to compute the mean value of the extended emission, subtract the stellar source, and obtain an estimate of the extended emission corresponding to that region. Figure \ref{fig:loc_stellar} shows the location of all stellar sources that are removed before the spectral index estimation.

\begin{figure}
	\centering
	\includegraphics[width=\linewidth]{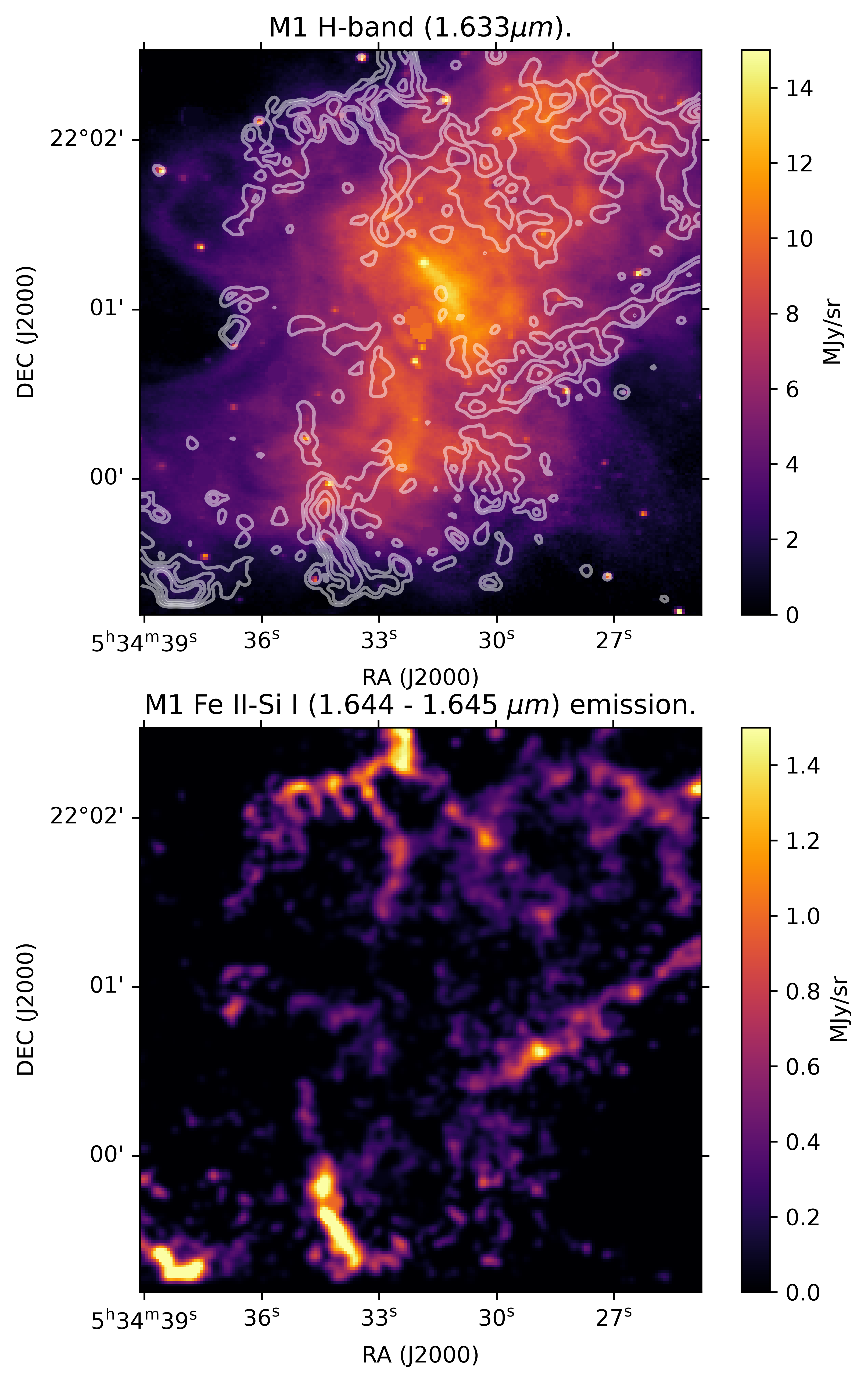}
	\caption{H-band observation with the contours of the Fe II and Si I location (top), and  Fe II and Si I  emission (bottom) within the filamentary structures of the Crab Nebula. For this, it was necessary to subtract the continuum emission using the Hcont observational data. }
	\label{fig:feii_image}
\end{figure}

The Hcont and the Fe II-Si I narrow band filters provide the necessary information for subtracting the extended emission related to the Fe II and Si I lines within the filamentary structures, observed in the OAGH/POLICAN H-band and JWST/NIRCam F162M broadband filters. Hcont represents a narrow wavelength region where the synchrotron emission is dominant. Using the Hcont maps, we scaled the expected flux to the Fe II-Si I narrow band wavelenght and subtracted the continuum synchrotron emission, leaving only the filamentary structures. Figure \ref{fig:feii_image} shows the Fe II and the Si I filamentary structures without the synchrotron emission. The Fe II and the Si I resembles the structure retrieved by \citet{Temim_spitzer_2006AJ....132.1610T} and \citet{HST_M1_2026ApJ...997...81B}, where the line emission highlights the dusty filamentary structures at near-infrared. We uses this information to subtract the line emission from the F162M and H-band observational data, leaving only the PWN emission.

From here, we use the JWST/NIRCam and OAGH/POLICAN observational datasets with the stellar sources, the Fe II, and the Si I emission subtracted to maintain consistency across all the flux and polarimetric analysis, described in Sections \ref{sec:total-flux}, \ref{sec:sync_subs}, and \ref{sec:pol_analysis}.

\subsubsection{The Modified Asymptotic estimator}
\label{sec:pmas}
The expressions in Equation \ref{eq:polican_eq} are used for the initial estimation of Stokes parameters, polarization fraction and angle. However, to keep consistency with the previous results obtained by polarimetric analysis, we are using the Modified Asymptotic (MAS) estimator expressions, shown in Equation \ref{eq:pmas}. Such an approximation is appropriate when calculating the polarimetric information for low-S/N data, which is critical for retrieval of polarimetric values of dust and synchrotron emission \citep{Plasz_10.1093/mnras/stu270}. 

\begin{equation}
	\begin{matrix}
		p_{_{_{MAS}}} = P\%-b^{2}\frac{1-e^{-P\%^2/b^2}}{2P\%}.\\
		\\
		\text{where} \\
		\\
		b = \sigma_u^2 \cos^2\theta_p + \sigma_q^2 \sin^2 \theta_p. \\
		\sigma_p = \sigma_q^2 \cos^2\theta_p + \sigma_u^2 \sin^2 \theta_p.  
	\end{matrix}
	\label{eq:pmas}
\end{equation}

Using the MAS estimator does not affect the polarimetric values with high S/N, but improves the estimation of the polarimetric fraction and angle estimation in low-S/N regions in their Stokes Q and U observational data, such as the SOFIA/HAWC+ data. Henceforth, every polarization fraction value (P\%) refers to the Polarization fraction retrieved by the MAS, and all polarimetric information is computed using this estimator. 

\subsubsection{Final considerations prior to the analysis.}

The OAGH/POLICAN 1.633~$\mathrm{\mu m}$, SOFIA/HAWC+ 89 and 154~$\mathrm{\mu m}$, and the IRAM/NIKA-I 2.0 mm data, from here, the four main observational datasets, show different nebular morphologies produced by different physical processes in different wavebands: near-infrared predominantly shows synchrotron emission, mid-infrared shows thermal dust emission, and the millimeter-wave band is also dominated by synchrotron, with a smaller contribution from excess millimeter emission. Following the considerations presented by \citet{DeLooze_2019MNRAS.488..164D}, which imply correcting the values due to the synchrotron emission decay and nebula expansion, and taking into account the correction of the near-infrared observational data for extinction using \textit{Av} values of 1.184 and 1.030 for the 1.62-1.633 and 4.8~$\mathrm{\mu m}$ data, respectively \citep{DeLooze_2019MNRAS.488..164D, Temim_2012ApJ...753...72T, Temim_2024ApJ...968L..18T}, the subtraction of the Fe II and the Si I lines filamentary emission from the F162M and H-band filters, and the subtraction of the stellar sources from the F162M, F480M, and the H-band data, from the JWST and OAGH/POLICAN, respectively, the data is ready for our analysis. The field analyzed corresponds to the inner $200 \times 200$ arcseconds of the Crab Nebula, focusing on the three filamentary structures south of the pulsar.  

\section{Total flux-density estimation.}
\label{sec:total-flux}
\begin{figure}
    
	\includegraphics[width=\columnwidth]{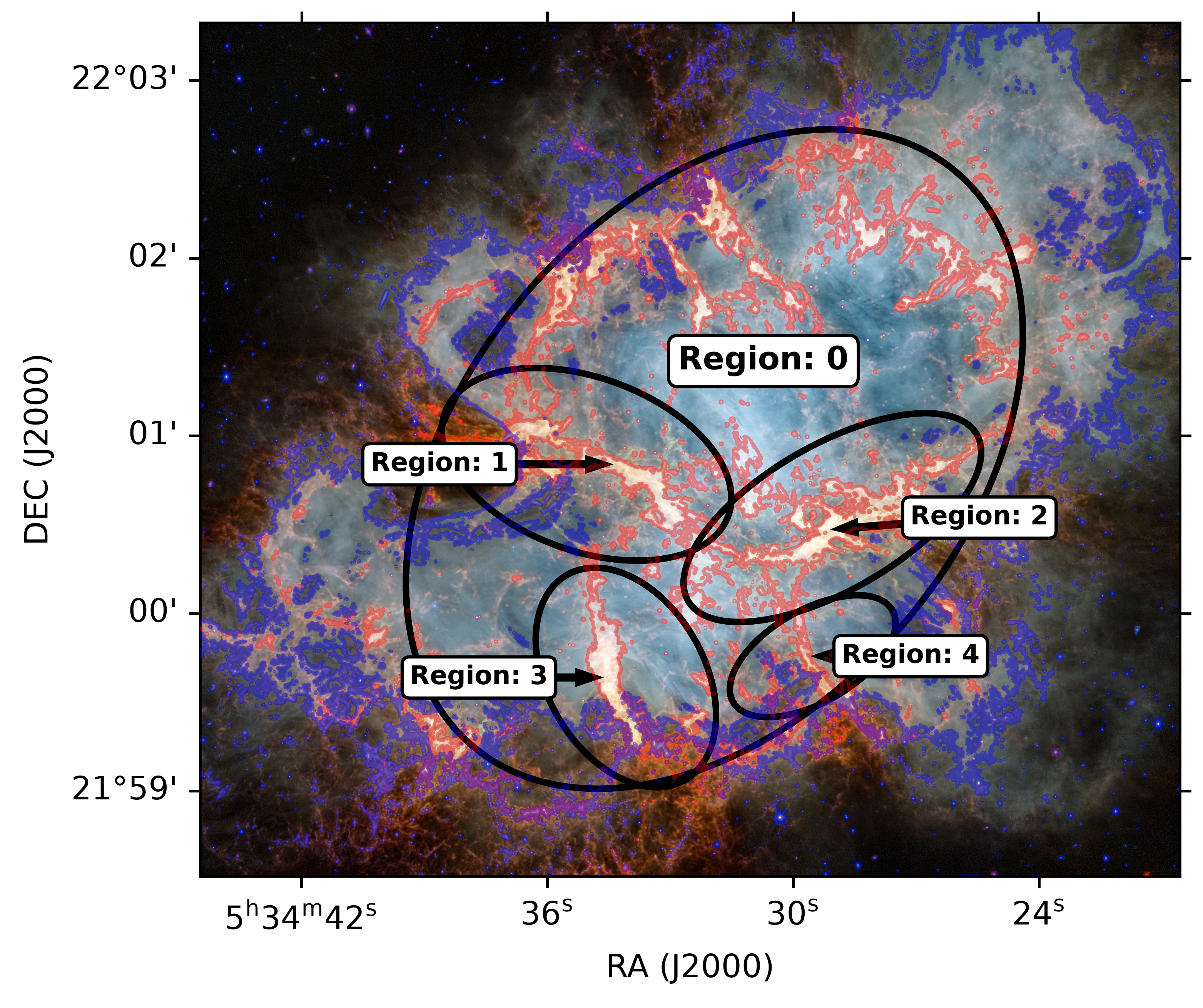}
   	\caption{Delimitation of the analyzed regions for the photometric aperture task performed over the inner region of the Crab Nebula and four apertures within it, focusing on the inner filamentary structures. These regions are defined for the entire extended emission nebula and the three filamentary structures, and are shown overplotted on the JWST image, the same as Figure \ref{fig:the_crab}. We highlighted the synchrotron PWN (blue) and the filamentary structures (red) contours from the JWST image for visualization purposes.}
\label{fig:fluxes}
\end{figure}

We estimate the flux and the polarimetric flux density within the central region using an elliptical photometric aperture centered on the Crab Nebula pulsar, defined as Region 0, and the additional regions, defined as regions 1, 2, 3, and 4, respectively. Table \ref{tab:tab_regions} enumerates the locations; the three initial photometric aperture locations were taken from \citet{Chastenet_2022MNRAS.516.4229C} and from the \citet{DeLooze_2019MNRAS.488..164D} analysis, centered on the pulsar and on the filamentary structures. Meanwhile, the fourth region was defined by us to take into account all the filamentary structure emission. Figure \ref{fig:fluxes} displays the photometric aperture together with the JWST image from Figure \ref{fig:the_crab}, where we highlighted the analyzed regions, the synchrotron emission, and the dusty filamentary structures for visualization purposes.


\begin{table}
    \centering
    \begin{tabular}{c|c|c|c}
         \hline
         \hline
         \textbf{Regions} &\textbf{Coordinates} &\textbf{Size} & \textbf{Rotation}\\
                 &(R.A.,DEC) &(arcsecs) &(degrees)\\
        \hline
            0   & RA: 05h34m31.92s  & 122 $\times$ 81.5 & $50^{\circ}$\\
            &DEC: 22d00m50.40s & &\\
            \hline
            1   & RA: 05h34m35.04s & $49.216\times28.115$  &$160^{\circ}$\\
            &DEC: 22d00m50.40s & &\\
            \hline
            2   & RA: 05h34m29.04s & $54.383 \times 23.575$&$30^{\circ}$\\
            &DEC: 22d00m32.40s & &\\
            \hline
            3   & RA: 05h34m34.08s & $38.607 \times 25.531$  &$120^{\circ}$\\
            &DEC: 21d59m38.40s & &\\
            \hline
            4   & RA: 05h34m29.52s & $30.0\times15.0$       &$30^{\circ}$\\
            &DEC: 21d59m45.60s & &\\
        \hline
        \hline
    \end{tabular}
    \caption{Defined analysis regions within the Crab Nebula structures, taken and adapted from \citet{DeLooze_2019MNRAS.488..164D} and \citet{Chastenet_2022MNRAS.516.4229C}. The fourth region is defined by ours due to the resolution to take into account all the filamentary structure emission.}
    \label{tab:tab_regions}
\end{table}

Table \ref{tab:fluxes} gives the estimated flux density retrieved using the photometric apertures, which has good agreement with the expected SED at near-infrared, mid-infrared, and millimeter wavelengths. The flux density estimation for Region 0 can be compared with the SED of the Crab Nebula emission, as described in subsection \ref{subsec:model_sed}. For the calculation of the uncertainties, we must take into account the values reported in the $\sigma$ frames of the image archives. Those frames contain the $\mathrm{ \sigma_{flux} }$ values reported per pixel for each observation, and they give the necessary information for the statistical uncertainties associated with the observational procedure.  The statistical uncertainties reported are the Stokes I sigma array treated with Equation \ref{eq:error_I}, where \textit{N} is the total value of pixels within the aperture, and $\sigma$ is the standard deviation reported at that pixel. In the case of IRAM/NIKA-I, we are taking into account the statistical uncertainties plus the value of the absolute calibration error of $10 \%$ \citep{Ritacco_2018A&A...616A..35R}. 

\begin{equation}
    \Delta_S = \sqrt{\sum_{i = 1}^{N} \sigma_i^2}.
    \label{eq:error_I}
\end{equation}


\begin{table*}
    \centering
    	\caption{Retrieved total flux densities within the photometric apertures for the four main datasets. We are performing the aperture photometry technique, as described in Section \ref{sec:total-flux}. The uncertainties reported for the flux values are the statistical uncertainties plus the calibration uncertainties for the IRAM/NIKA-I flux values \citep{Ritacco_2018A&A...616A..35R}.}
	\label{tab:fluxes}
	\begin{tabular}{ccccc} 
		\hline
        \hline
		\textbf{Regions} & \textbf{OAGH/POLICAN ($\mathrm{1.633~\mu m}$)} & \textbf{SOFIA/HAWC+ ($\mathrm{89~\mu m}$)} &\textbf{SOFIA/HAWC+ ($\mathrm{154~\mu m}$)} & \textbf{IRAM/NIKA-I (2.0mm)} \\
        & Jy  & Jy & Jy &Jy\\
		\hline
        \hline
        0                     & $3.904 \pm 0.002$ & $133.77 \pm 0.148$ & $69.42 \pm 0.031$&$121.38 \pm 0.011\pm 12$\\
		1                     & $0.501 \pm 0.001$ & $31.72 \pm 0.056$& $13.20 \pm 0.013$&$18.48 \pm 0.004\pm 1.8$\\
		2                     & $0.600 \pm 0.001$ & $36.54 \pm 0.054$ & $13.89\pm 0.13$&$17.65 \pm 0.004\pm 1.7$\\
		3                     & $0.265 \pm 0.001$ & $12.11 \pm 0.045$ & $6.63 \pm 0.011$&$9.40 \pm 0.003\pm 0.9$\\
		4                     & $0.103 \pm 0.001$ & $9.34 \pm 0.032$ & $3.79 \pm 0.008$&$4.10 \pm 0.002\pm 0.4$\\
		\hline
        \hline
     \end{tabular}
\end{table*}
\begin{table*}
	\centering
		\caption{Retrieved density fluxes from the JWST F162M and F480M observational data, and the expected synchrotron density fluxes at 89~$\mathrm{\mu m}$, 154~$\mathrm{\mu m}$, and 2.0mm, only for Region 0, using photometric aperture technique. The modeled synchrotron maps building process, where the density fluxes were retrieved, is described in Section \ref{sec:sync_subs}.}  
	\label{tab:fluxes_sync}
	\begin{tabular}{cccccc} 
        \hline
        \textbf{Regions} & \textbf{JWST F162M ($1.62~\mu m$)} & \textbf{JWST F480M ($4.8~\mu m$)}  & \textbf{89~$\mathrm{\mu m}$ (Modeled)}& \textbf{154~$\mathrm{\mu m}$ (Modeled)} & \textbf{2.0mm (Modeled)}\\
        & Jy & Jy  & Jy & Jy &Jy\\
        \hline
        \hline
        0 & $4.05 \pm0.0004$ & $7.49\pm0.0004$&$24.10 \pm0.004$ & $30.96\pm0.008$ & $102.217\pm0.026$\\
         \hline
	\end{tabular}
\end{table*}

\subsection{Description of the modeled SED.}
\label{subsec:model_sed}

\begin{figure*}
    
    \includegraphics[width=\linewidth]{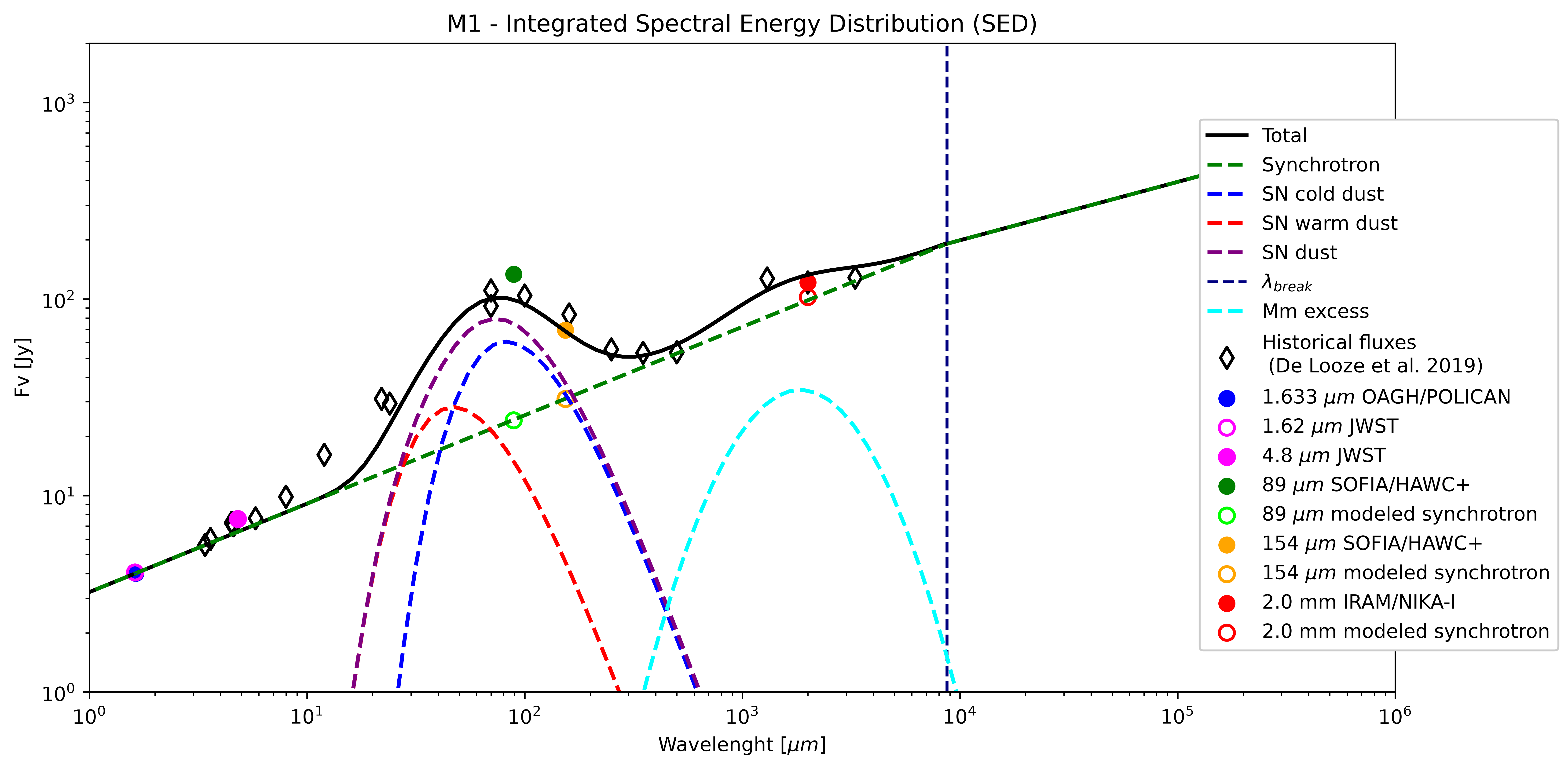}
   \caption{Total flux density SED estimation and the historical fluxes from the \citet{DeLooze_2019MNRAS.488..164D} analysis. The four main observational flux densities are displayed as reported in Table \ref{tab:fluxes} for Region 0. The initial estimation of this SED takes into account the emission of amorphous Carbon grains within the filamentary structures of the nebula, with a size of $a = 1.0 \mu m$. The temperatures of the cold and warm dust are fixed at $T_{warm} = 70$ K and $T_{cold} = 40$ K. The modeled synchrotron flux density at 89~$\mathrm{\mu m}$, 154~$\mathrm{\mu m}$, and 2.0 mm is calculated over the expected emission maps, generated in Section \ref{sec:sync_subs}, and their values are reported in Table \ref{tab:fluxes_sync}.}

\label{fig:sed}
\end{figure*}

The reported emission processes from the near-infrared to radio emission in the Crab Nebula are the following: synchrotron related to the PWN, interstellar (IS) dust, dust related to the filamentary structures by cold and warm dust, and a millimeter excess. For our analysis, we discarded the IS emission and centered only on the synchrotron component, the mid-infrared emission of the dusty filamentary structures, and the millimeter excess emission.

The synchrotron radiation is generally characterized by a non-thermal power-law spectrum, which can be modeled as shown in Equation \ref{eq:sync_power_law}, with $a$ being a scaling factor that guarantees continuity between the two power-law slopes, and where the reference frequency is chosen as $\mathrm{\nu_0 = 1.4}$ GHz. Following the description in \citet{DeLooze_2019MNRAS.488..164D}, we set the IR and radio values as $\mathrm{\alpha_{radio} = 0.297}$, and $\mathrm{\alpha_{IR} = 0.45}$, which are consistent with the modeling of the synchrotron power law, and $\mathrm{\lambda_{break}}$ value was fixed at 8.7 mm to maintain consistency with the general modeled SED. 

\begin{equation}
\begin{matrix}
 F_{\nu} =
\begin{cases}
F_{\nu_0}\times \left(\frac{\nu}{\nu_0}\right)^{-\alpha_{IR}} \times a \ \ \ \ \ \ \text{when} \ \ (\lambda < \mathrm{\lambda_{break}}).\\
F_{\nu_0} \times \left(\frac{\nu}{\nu_0}\right)^{-\alpha_{radio}} \ \ \ \ \ \ \text{when} \ \ (\lambda \ge \mathrm{\lambda_{break}}).\\
\end{cases}
\\
\text{with}\\
a =\left(\frac{\mathrm{\nu_{break}}}{\nu_0}\right)^{+\alpha_{IR}} \times  \left(\frac{\mathrm{\nu_{break}}}{\nu_0}\right)^{-\alpha_{radio}}.
\end{matrix}
\label{eq:sync_power_law} 
\end{equation}

The supernova dust-modeled emission follows the consideration of the two-component dust available in the extended structure of the Crab: The cold + warm combination, and it can be modeled with an optically thin MBB with a fixed dust composition, where the dust emission can be described in Equation \ref{eq:mbb}, where $\mathrm{D}$ is the distance to the Crab Nebula, $\kappa_{\nu}$ is the mass absorption coefficient of a grain, and $B_{\nu}$ is the Planck function. It is possible to reconstruct the emissivity of the dust by taking into account the final inference of the \citet{DeLooze_2019MNRAS.488..164D} model, exposed in their Table 4, using the $\kappa_{\nu}$ spectrum values for the amorphous Carbon grains (a-C) with radii $\mathrm{r = 1 \mu m}$, and fixing the dust temperature in $\mathrm{T_{cold} = 41}$ K, and $\mathrm{T_{warm} = 70}$ K, and with a total mass of $\mathrm{M_{total} = 0.039 M_{\odot}}$. 


\begin{equation}
    F_{\nu} = \frac{M_{dust}}{D^2} \kappa_{\nu}B_{\nu}\left(T_{dust}\right).
    \label{eq:mbb}
\end{equation}

Finally, the millimeter excess emission model is described assuming the spectrum given in Equation \ref{eq:mm_excess}, with a $\mathrm{\sigma}$ value equal to 0.27, a peak frequency of $\mathrm{\nu_{break} = 163}$ GHz, and a peak amplitude of $\mathrm{F_{mm, peak} = 69}$ Jy. All of these values are within the parameter space reported by \citet{DeLooze_2019MNRAS.488..164D}, following their optimal SED modeling. An exploration of the parameter solution space is beyond the scope of this paper. 

\begin{equation}
    F_{\nu} = F_{mm, peak} \times \exp{\left(-\frac{\log\left(\nu/\nu_{peak}\right)^2}{2\sigma^2}\right)}.
    \label{eq:mm_excess}
\end{equation}  

The observational datasets are compared with the SED. These values offer clues about the spectral behavior of the Crab emission across multiple wavelength bands, as a consequence of the different emission processes mentioned above. A reconstruction of the SED is displayed in Figure \ref{fig:sed} for total flux density. There, we include all the historical and the synchrotron-expected emission density fluxes, retrieved from the \citet{DeLooze_2019MNRAS.488..164D} analysis, and the flux density retrieved from the synchrotron maps generated in Section \ref{sec:sync_subs}.  


\section{Synchrotron estimation and subtraction}
\label{sec:sync_subs}

\begin{figure}
    \centering
    \includegraphics[width=\linewidth]{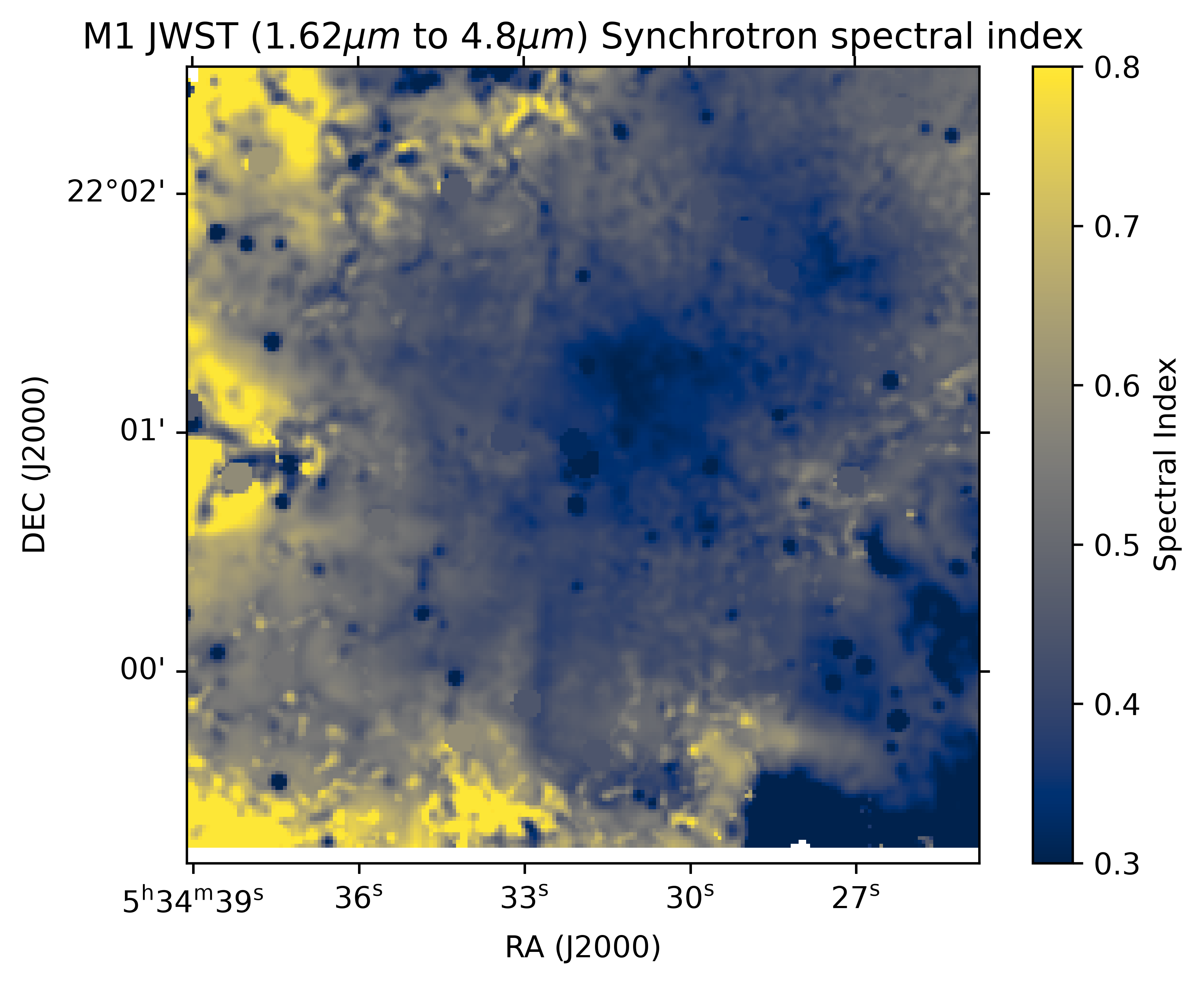}
    \includegraphics[width=\linewidth]{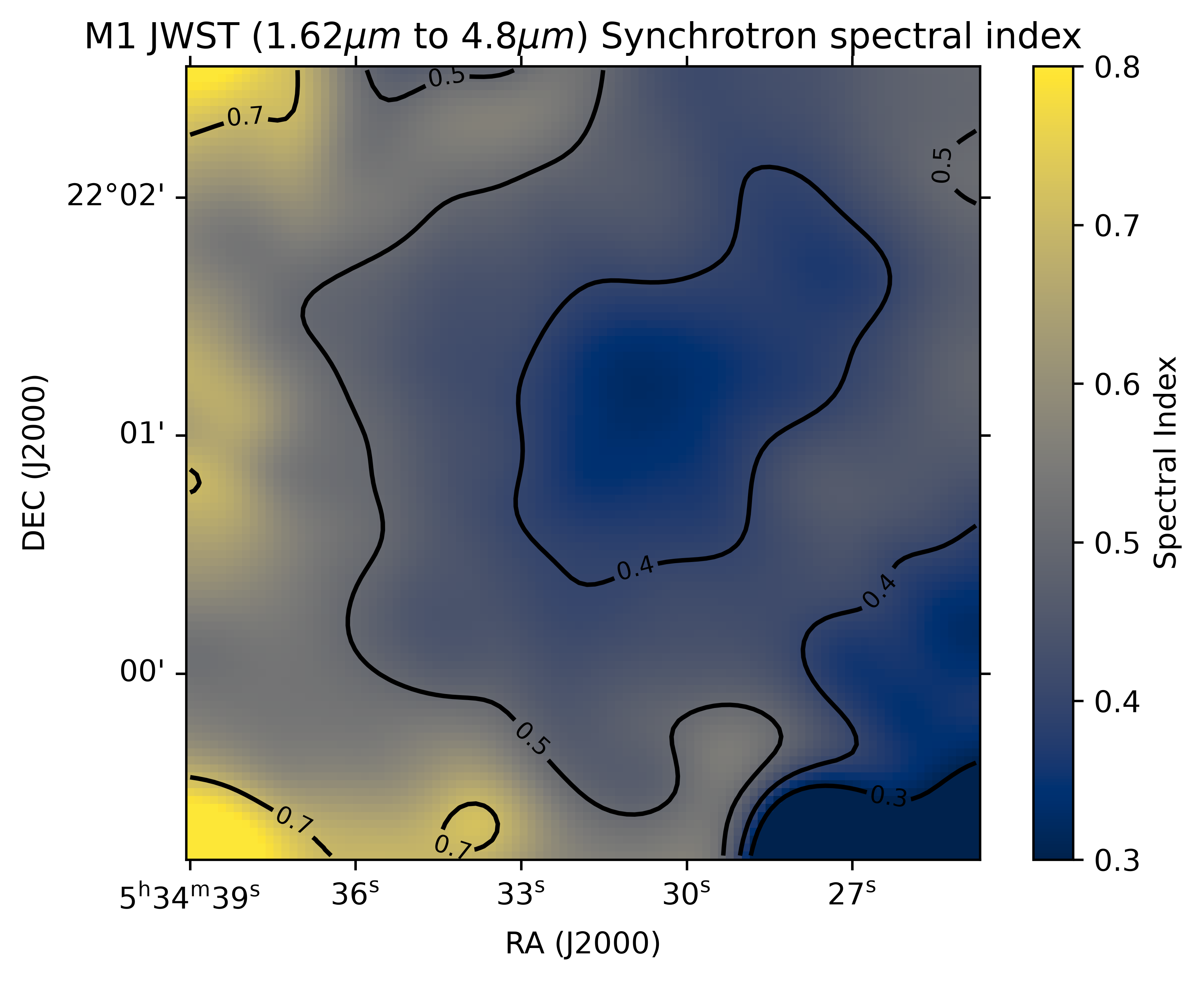}
    \caption{Synchrotron Spectral Index maps convolved to the OAGH/POLICAN (top) and IRAM/NIKA-I (bottom) resolution, respectively. In the first map, even though the stellar source, the Fe II and Si I subtraction tasks were performed. There are some of regions with spectral indices contaminated by stellar sources and the line emission. However, their influence in the second map is negligible due to the convolution processes, and their spectral index values are overwhelmed by the extended emission PWN synchrotron spectral index.}
    \label{fig:sync_spectral_1}
\end{figure}

To generate the estimated synchrotron emission for each waveband, we follow the method described by \citet{Temim_2012ApJ...753...72T}, where they estimated the synchrotron spectral index using the 3.6 and 4.8~$\mathrm{\mu m}$ synchrotron-dominated data retrieved from observations performed by IRAC. Due to the changes related to the expansion of the PWN \citep{Temim_2024ApJ...968L..18T, DeLooze_2019MNRAS.488..164D}, JWST/NIRCam data at 1.62 and 4.8~$\mathrm{\mu m}$ will be useful to the calculation of the actual synchrotron spectral index. Equation \ref{eq:sync_spec_index} shows the expression to compute the index map, where $F$ is the surface brightness and $\lambda$ is the wavelength of the data. Figure \ref{fig:sync_spectral_1} shows the spectral index map at the OAGH/POLICAN and the IRAM/NIKA-I resolutions, respectively.

\begin{equation}
\alpha = \frac{\ln{(F_1 / F_2)}}{\ln{(\lambda_1 / \lambda_2)}}.
    \label{eq:sync_spec_index}
\end{equation}

{$F_1$ and $F_2$, and $\lambda_1$ and $\lambda_2$ are the values from the 1.62 and 4.8~$\mathrm{\mu m}$ observations, respectively. It is then possible to estimate the synchrotron emission in the current wavebands and subtract its contribution to focus on the morphology of the filamentary structures. For this purpose, we used Equation \ref{eq:sync_sub}, where $i$ refers to the surface brightness from the image from which the extrapolated synchrotron emission is being subtracted, and \textit{res} indicates the surface brightness residual value related to the result of the subtraction procedure.} 

\begin{equation}
    F_{i,res} = F_i - F_{\mathrm{1.62\mu m}}(\mathrm{1.62\mu m}/\lambda_i)^{-\alpha}.
    \label{eq:sync_sub}
\end{equation}

\begin{figure*}
    \centering
    \includegraphics[width=0.9\linewidth]{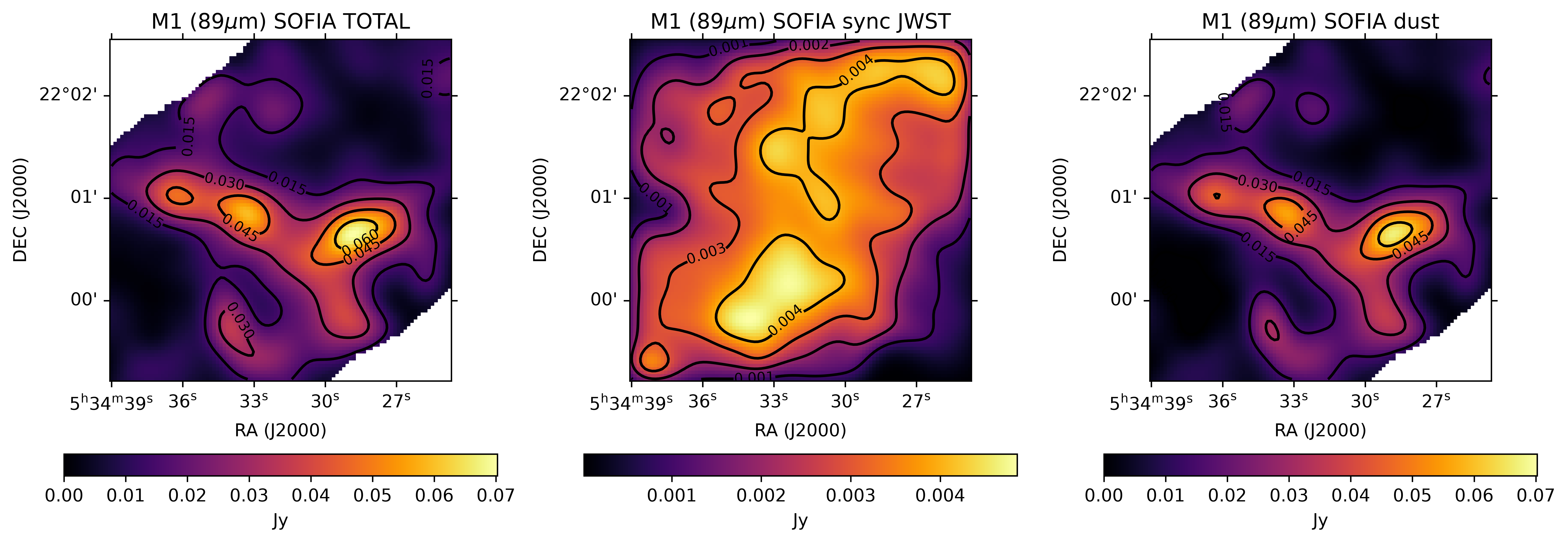}
    \includegraphics[width=0.9\linewidth]{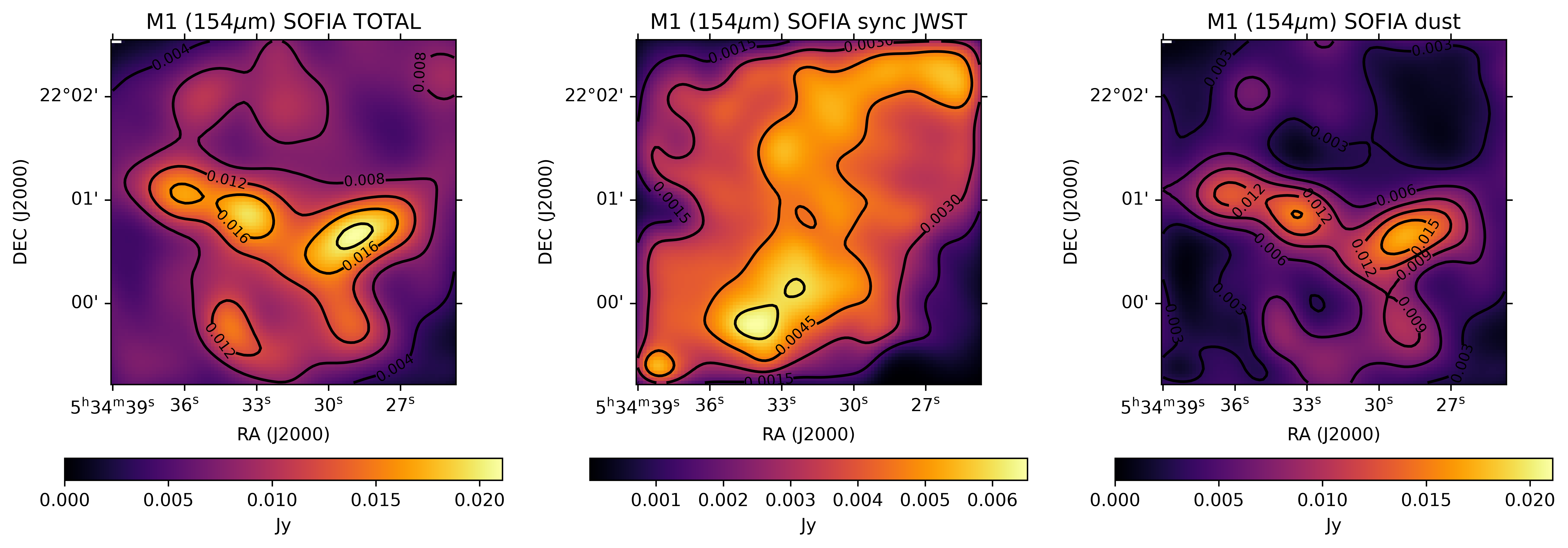}
    \includegraphics[width=0.9\linewidth]{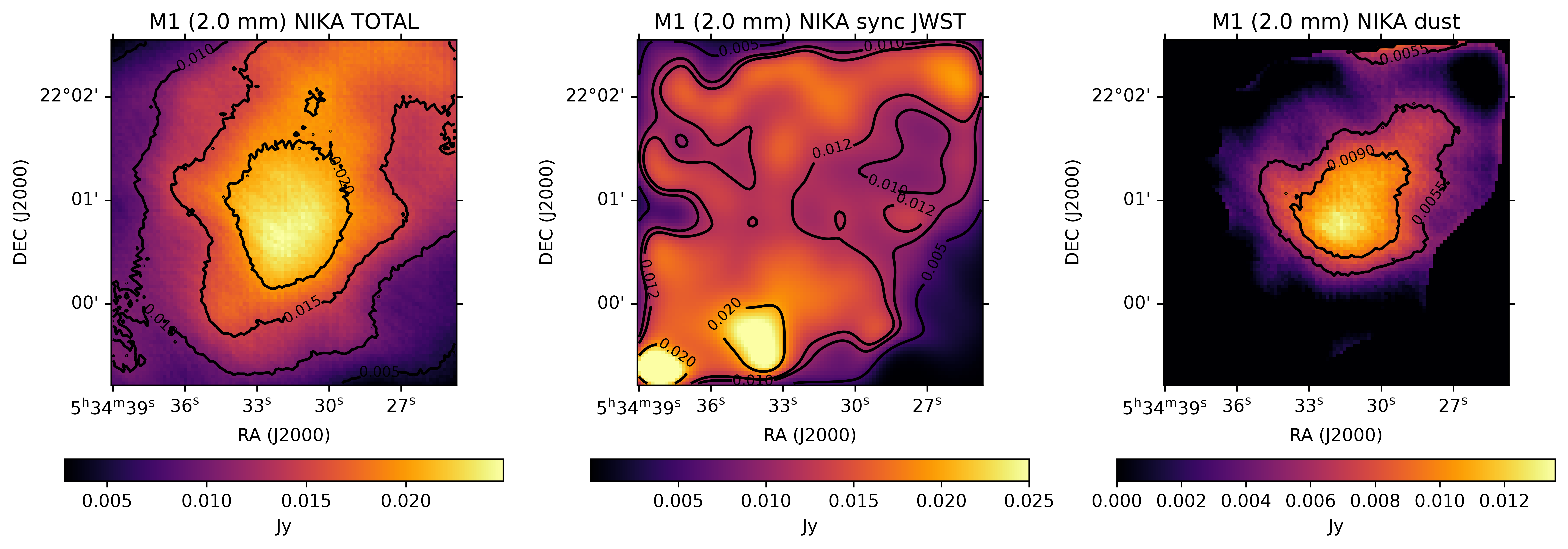}
    \caption{Original Stokes I maps, estimated synchrotron emission maps, and synchrotron-subtracted Stokes I maps from SOFIA/HAWC+ 89~$\mathrm{\mu m}$ (top) and 154~$\mathrm{\mu m}$ (middle) and IRAM/NIKA-I 2.0~mm data (bottom), respectively. The contours of each map show intensity levels for purposes of visualizing the extended emission features.}
    \label{fig:sofia_nika_sync_subs}
\end{figure*}

Once the synchrotron spectral index is estimated, it is possible to build the synchrotron expected emission maps and perform the subtraction procedure for the SOFIA/HAWC+ and IRAM/NIKA-I \citep{Temim_2012ApJ...753...72T, Temim_2024ApJ...968L..18T, DeLooze_2019MNRAS.488..164D}. Figure \ref{fig:sofia_nika_sync_subs} shows the original maps, the expected synchrotron emission maps, and the residual maps after removal of synchrotron emission for the 89~$\mathrm{\mu m}$, 154~$\mathrm{\mu m}$, and 2.0 mm data, respectively. The purpose of this task is to retrieve the actual emission from the dusty filamentary structures at mid-infrared and the millimeter excess, as well as the polarimetric information related to these structures. Table \ref{tab:fluxes_sync} enumerates the synchrotron density fluxes, where the values were retrieved using the same photometric aperture extension as in Section \ref{sec:total-flux}.

\section{Polarimetric analysis.}
\label{sec:pol_analysis}
We compute the polarimetric fluxes from the I, Q, and U Stokes parameters. Table \ref{tab:polfluxes} enumerates the fluxes retrieved at each of the analyzed regions within the nebula. The error propagation is computed using Equation \ref{eq:sigma_stokes}, which transforms the Stokes uncertainties from flux units to percentages. The relation between the polarized and total flux retrieved by SOFIA/HAWC+ is related to the filamentary structures and the presence of various types of dust species within the nebula. \citet{DeLooze_2019MNRAS.488..164D} enunciates that the SED can be modeled using amorphous Carbon grains; however, another dust species could be present. \citet{Chastenet_2022MNRAS.516.4229C} performed an initial polarimetric analysis over the hypothesis that only the silicate-type dust species could emit polarized radiation and could be aligned efficiently with the magnetic field of the Crab. 

\begin{equation}
\begin{matrix}
    \sigma_{q} = \frac{1}{I}\sqrt{\sigma_Q^{2} + \sigma_{I}^{2} \frac{Q^{2}}{I^{2}}}, \\
    \\
    \sigma_{u} = \frac{1}{I}\sqrt{\sigma_U^{2} + \sigma_{I}^{2} \frac{U^{2}}{I^{2}}}.
\end{matrix}
\label{eq:sigma_stokes}
\end{equation}

\begin{table*}
    \centering
	\caption{Retrieved polarized flux densities within the photometric apertures.}
	\label{tab:polfluxes}
	\begin{tabular}{lcccc} 
		\hline
        \hline
		\textbf{Regions} & \textbf{OAGH/POLICAN ($\mathrm{1.633~\mu m}$)} & \textbf{SOFIA/HAWC+ ($\mathrm{89~\mu m}$)} &\textbf{SOFIA/HAWC+ ($\mathrm{154~\mu m}$)} & \textbf{IRAM/NIKA-I (2.0mm)} \\
        & Jy  & Jy & Jy &Jy\\
		\hline
        \hline
        0  & $0.56 \pm 0.004$ & $6.073 \pm 0.38$ & $6.64 \pm 0.08$& $13.33 \pm 0.02 \pm 1.3$\\
		1                  & $0.048 \pm 0.001$ & $1.797 \pm 0.15$& $1.093\pm 0.039$&$3.043 \pm 0.007 \pm 0.3$\\
		2                  & $0.120 \pm 0.001$ & $1.601 \pm 0.14$ & $1.73 \pm 0.038$&$3.11 \pm 0.007 \pm 0.3$\\
		3                  & $0.065 \pm 0.001$ & $1.75 \pm 0.12$ & $0.744 \pm 0.032$&$0.87 \pm 0.007  \pm 0.09$\\
		4                  & $0.026 \pm 0.001$ & $0.472 \pm 0.09$ & $0.292 \pm 0.023$&$0.505 \pm 0.005  \pm 0.05$\\
		\hline
	\end{tabular}
\end{table*}

\begin{figure*}
    
    \includegraphics[width=1.0\linewidth]{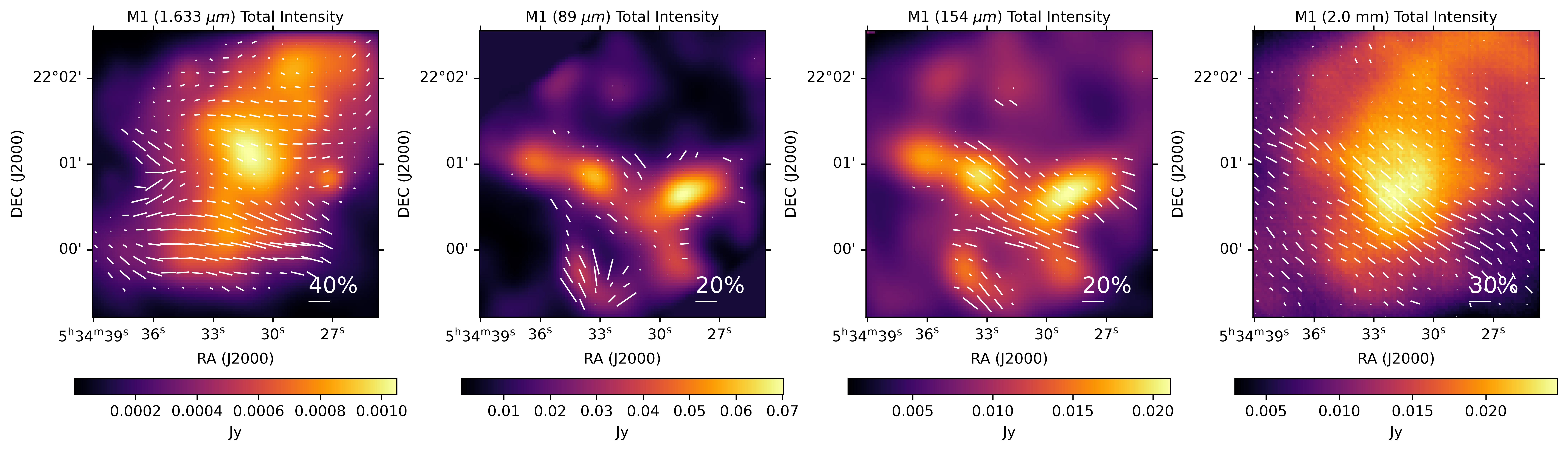}
   \caption{Polarization vectors plotted over the Stokes I extended emission maps from the 1.633, 89, 154 $\mathrm{\mu m}$ (left, middle-left, and middle-right, respectively), and 2.0~mm (right) observational data. The scale vector corresponds to the maximum-polarization-fraction estimate for each map.}
    \label{fig:all_ivec}
\end{figure*}
Using the information from the I, Q, and U Stokes parameters, it is possible to retrieve the polarized fraction of the integrated flux density within the regions previously defined. The polarization fraction within the regions gives an initial estimation of their characteristics at different wavebands, and the extended emission analysis gives a better estimation of the polarimetric data for the Crab Nebula. Figure \ref{fig:all_ivec} shows the polarization vectors from the four main observational datasets. However, these estimations, along with the photometric data, contain all the physical processes that could cause the polarized radiation at every analyzed waveband. We subtracted the OAGH/POLICAN polarimetric data from SOFIA/HAWC+ and from IRAM/NIKA-I to efficiently constrain the polarization values related to the dust within the filamentary structure of the nebula and the polarization behavior of the millimeter excess emission. We used the OAGH/POLICAN ($\mathrm{P_{POLICAN}}$ and $\mathrm{\theta_{POLICAN}}$) data as a template of the polarized radiation produced by synchrotron emission to exclude the estimation caused by it and retrieve the polarization values related to the dusty filamentary structures at $\mathrm{84}$ and $\mathrm{154~\mu m}$, and at the millimeter excess emission at 2.0mm. Equation \ref{eq:sync_stokes} shows the derived synchrotron I, Q, and U Stokes parameters, related to the information in the OAGH/POLICAN Crab Nebula results. The $f_{sync}$ represents the total fraction of synchrotron emission associated with the previous estimation, and $I_{sync} = f_{sync} \times I$, with $I$ equal to the intensity information related to SOFIA/HAWC+ and IRAM/NIKA-I \citep{Chastenet_2022MNRAS.516.4229C}. 

\begin{equation}
    \begin{matrix}
        I_{sync} = f_{sync} \times I. \ \ \ \ \ \ \ \  \ \ \ \ \ \ \ \ \ \ \ \ \ \ \ \ \\
        P_{sync} = P_{{POLICAN}} \times I_{sync}. \ \ \ \ \ \ \ \ \\
        Q_{sync} = P_{sync} \times \cos(2\theta_{{POLICAN}}). \\
        U_{sync} = P_{sync} \times \sin(2\theta_{{POLICAN}}).
    \end{matrix}    
    \label{eq:sync_stokes}
\end{equation}

Equations \ref{eq:sofia_dust} and \ref{eq:nika_dust} show the treatment of the Stokes parameters that must be followed to retrieve the polarimetric information related to the dust and millimeter excess emission. 

\begin{equation}
    \begin{matrix}
        I_{dust} = I_{HAWC+} - f_{sync}\times I_{SOFIA}.\\
        Q_{dust} = Q_{HAWC+} - Q_{sync}. \ \ \ \ \ \ \ \ \ \ \ \ \ \\\
        U_{dust} = U_{HAWC+} - U_{sync}. \ \ \ \ \ \ \ \ \ \ \ \ \ \ \  \\
    \end{matrix}
    \label{eq:sofia_dust}
\end{equation}

\begin{equation}
    \begin{matrix}
        I_{exc} = I_{mm} - f_{sync}\times I_{mm}.\\
        Q_{exc} = Q_{mm} - Q_{sync}. \ \ \ \ \ \ \ \  \\
        U_{exc} = U_{mm} - U_{sync}. \ \ \ \ \ \ \ \ \  \\
    \end{matrix}
    \label{eq:nika_dust}
\end{equation}

\begin{figure}
    \centering
    \includegraphics[width=1.0\linewidth]{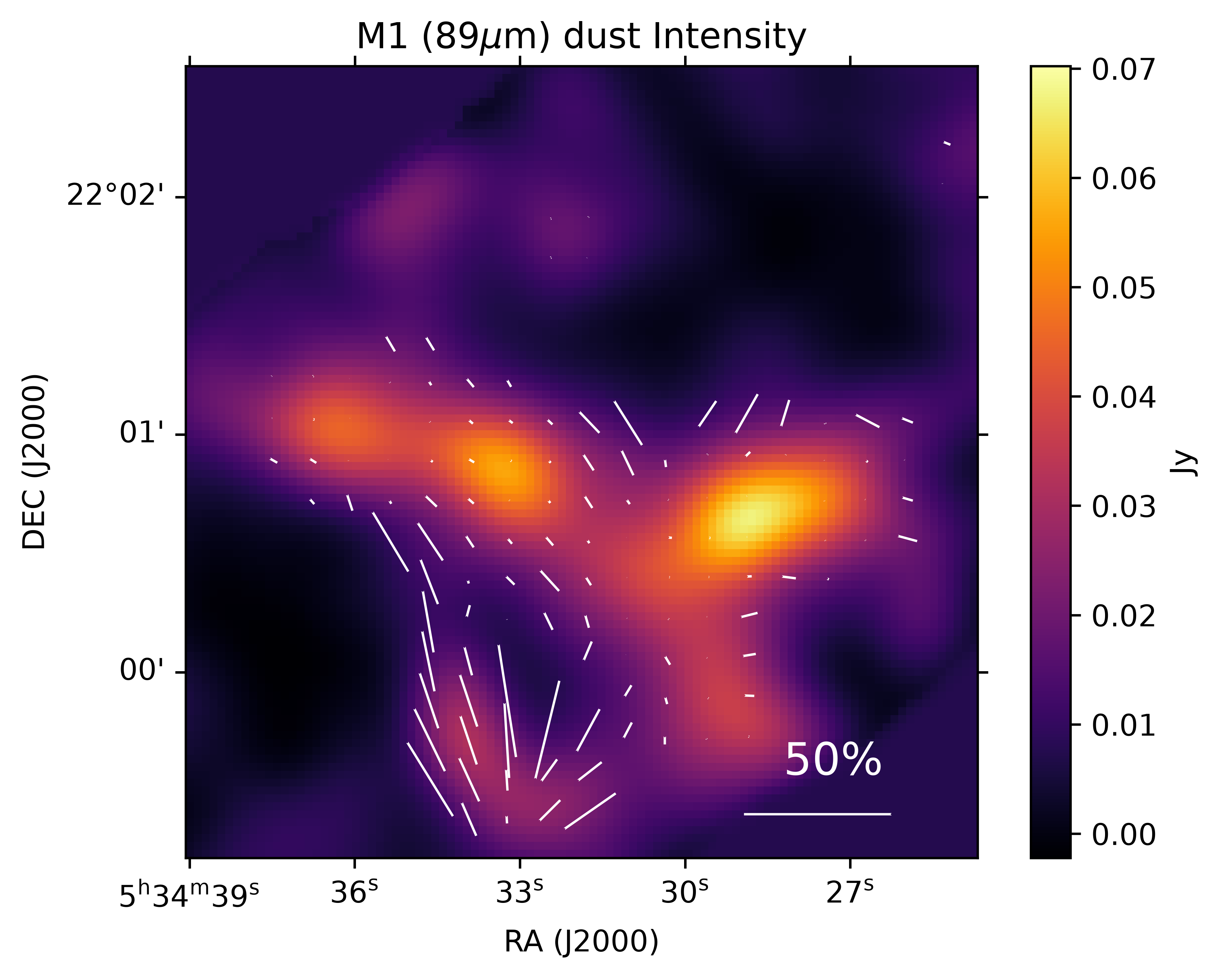}
    \caption{Extended emission polarization vectors plotted over the Stokes I dust map from $\mathrm{89~\mu m}$ observational data after the synchrotron subtraction. The scale vector corresponds to the maximum polarization-fraction estimate for each map.}
    \label{fig:sofia_dust}
\end{figure}

\begin{figure}
    \centering
    \includegraphics[width=1.0\linewidth]{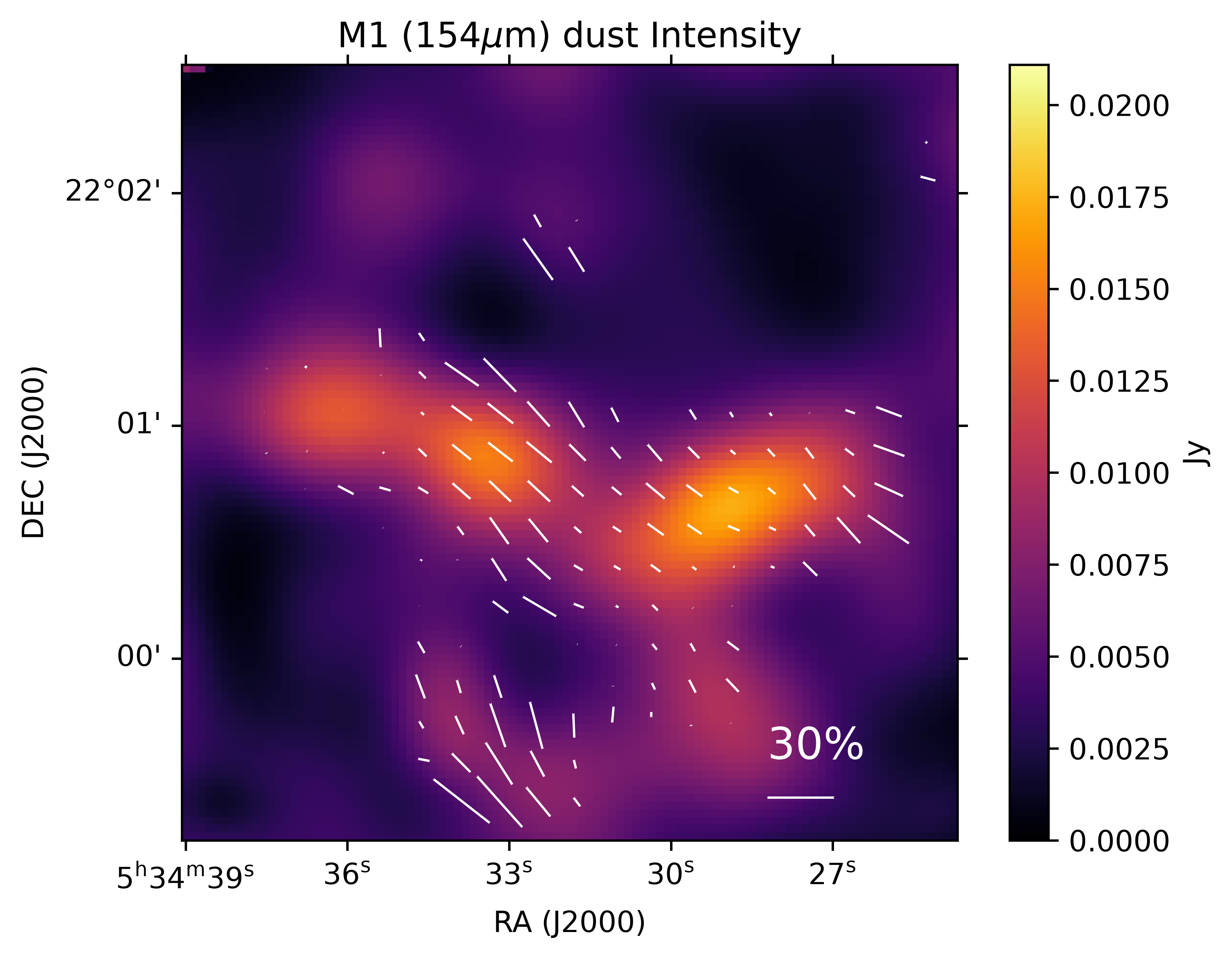}
    \caption{Extended emission polarization vectors plotted over the Stokes I dust map from $\mathrm{154~\mu m}$ observational data after the synchrotron subtraction. The scale vector corresponds to the maximum polarization-fraction estimate for each map.}
    \label{fig:sofia2_dust}
\end{figure}

\begin{figure}
    \centering
    \includegraphics[width=1.0\linewidth]{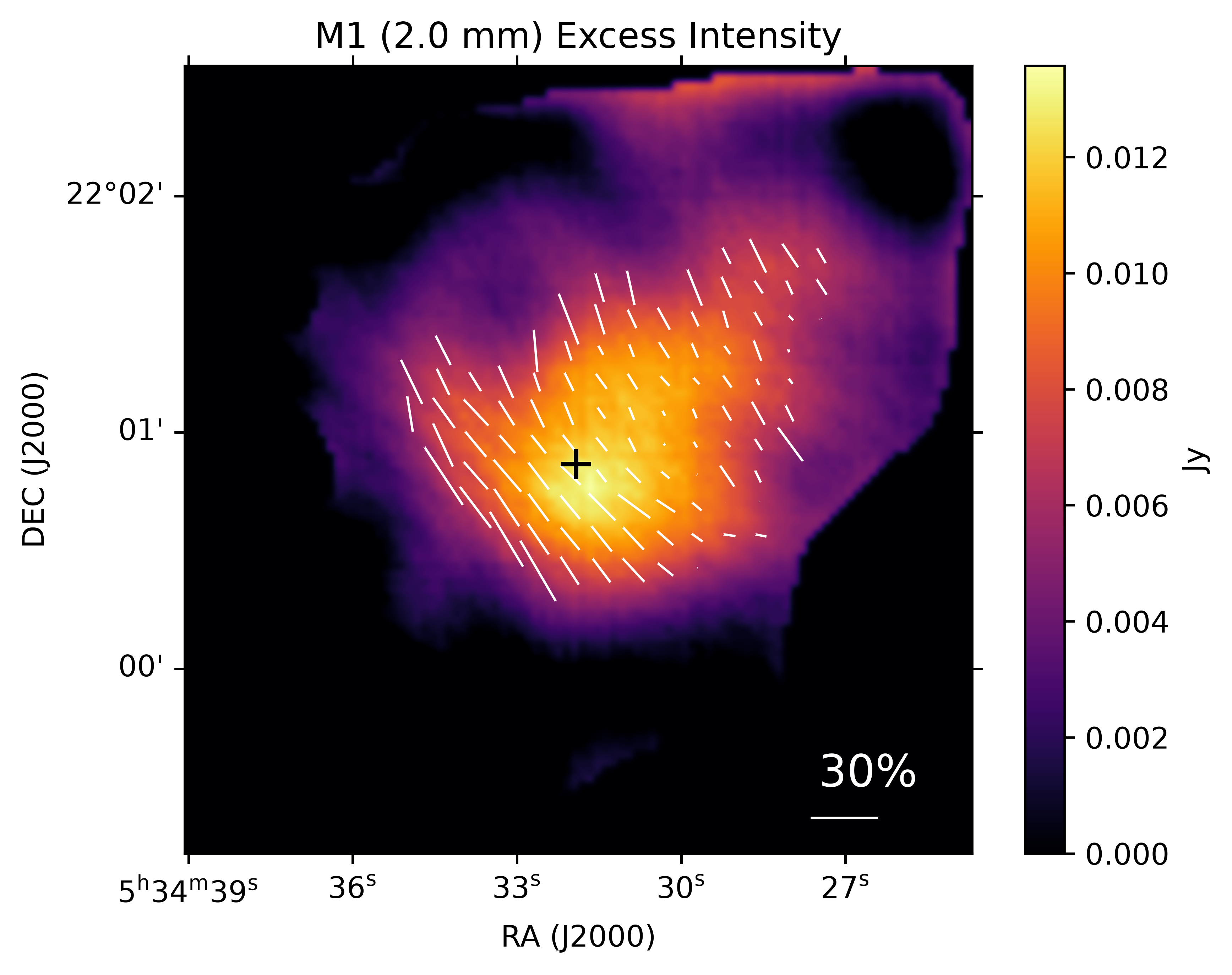}
    \caption{Extended emission polarization vectors plotted over the Stokes I millimeter excess map from 2.0~mm observational data after the synchrotron subtraction. The scale vector corresponds to the maximum polarization-fraction estimate for each map.}
    \label{fig:nika_excess}
\end{figure}

Once the synchrotron estimation was subtracted from the Stokes I, Q, and U, it is possible to compute the polarization fraction values related to the dust emission and the millimeter excess, respectively. Table \ref{tab:fluxes_dust} lists the total and polarized flux densities, and the polarization fractions before and after the synchrotron subtraction within the regions defined in Section \ref{sec:total-flux}. Figures \ref{fig:sofia_dust}, \ref{fig:sofia2_dust}, and \ref{fig:nika_excess} show the Stokes I related to the dust emission within the filamentary structures at $\mathrm{89~\mu m}$, $154~\mu m$,  and related to the millimeter excess emission at 2.0~mm. The vectors show the polarization fraction values and angle behavior of the dust and the millimeter excess, respectively. The polarization fraction of the vector distribution in the SOFIA/HAWC+ data at $\mathrm{89~\mu m}$ shows that the fraction value over the dust filament distribution seems to increase when the synchrotron contribution has been subtracted. The millimeter excess emission results show that, even with the synchrotron subtraction, the nebula's inner regions, near the pulsar emission, are recovered. This result may indicate that the synchrotron emission is related to a different population of synchrotron particle emission located near the pulsar. Table \ref{tab:millimeter_fluxes_dust} shows the flux density and the polarization fraction before and after the synchrotron subtraction for the 2.0~mm data. 

\begin{table*}
    \centering
	\caption{Dust total flux densities and polarization fraction within the photometric apertures. \textit{Top: } $\mathrm{89~\mu m}$, \textit{Bottom: }$\mathrm{154~\mu m}$. This table enumerates the total flux densities after the synchrotron subtraction, and the polarization fraction values before and after the synchrotron subtraction. }
	\label{tab:fluxes_dust}
	\begin{tabular}{lcccc} 
		\hline
        \hline
		\textbf{Regions} & \textbf{SOFIA/HAWC+ ($\mathrm{89~\mu m}$)} & \textbf{SOFIA/HAWC+ ($\mathrm{89~\mu m}$)} & \textbf{SOFIA/HAWC+ ($\mathrm{89~\mu m}$)} &\textbf{SOFIA/HAWC+ ($\mathrm{89~\mu m}$)} \\
        & Jy (Total flux) & Jy (Polarized flux) & PF (\%) &  PF (\%) sync-subtracted\\
		\hline
        \hline
        0                  &  $117.57 \pm 0.148$ & $6.68 \pm 0.003$ & $4.535 \pm 0.172$ &$5.679 \pm 0.234$\\
		1                  &  $29.65 \pm 0.056$ & $1.65 \pm 0.005$ & $5.657 \pm 0.325$ & $5.552\pm 0.362$\\
		2                  &  $34.27 \pm 0.054$ & $0.79 \pm 0.004$ & $4.375 \pm 0.274$ & $2.280 \pm 0.301$\\
		3                  &  $10.45 \pm 0.045$  & $2.16 \pm 0.011$ & $14.514 \pm 0.675$ & $20.700 \pm 0.826$\\
		4                  &  $8.82 \pm 0.032$  & $0.255 \pm 0.011$ & $5.001 \pm 0.665$ & $2.810 \pm 0.734$\\
		\hline
        \hline
        & \textbf{SOFIA/HAWC+ ($\mathrm{154~\mu m}$)} &\textbf{SOFIA/HAWC+ ($\mathrm{154~\mu m}$)} & \textbf{SOFIA/HAWC+ ($\mathrm{154~\mu m}$)} &\textbf{SOFIA/HAWC+ ($\mathrm{154~\mu m}$)}\\
        & Jy (Total flux) & Jy (Polarized flux) & PF (\%) &  PF (\%) sync-subtracted \\
        \hline
        \hline
        0                  &  $41.78 \pm 0.031$   & $4.43 \pm 0.002$    & $9.138 \pm 0.076$& $10.606 \pm 0.132$\\
		1                  &  $9.58\pm 0.013$      & $0.82\pm 0.004$     & $7.992 \pm 0.205$& $8.590 \pm 0.299$\\
		2                  &  $10.18 \pm 0.013$   & $1.03 \pm 0.004$   & $12.117 \pm 0.330$& $10.102 \pm 0.263$\\
		3                  &  $3.72 \pm 0.011$     &  $0.59 \pm 0.008$   & $10.768 \pm 0.189$& $15.825 \pm 0.576$\\
		4                  &  $2.79 \pm 0.011$     &  $0.20 \pm 0.008$   & $7.393 \pm 0.417$& $7.147 \pm 0.594$\\
		\hline
        \hline

	\end{tabular}
\end{table*}

\begin{table*}
    \centering
	\caption{Millimeter excess emission total and polarized flux densities, and integrated polarization fraction within the central photometric aperture.}
	\label{tab:millimeter_fluxes_dust}
	\begin{tabular}{lcccc} 
		\hline
        \hline
		\textbf{Regions} &  \textbf{IRAM/NIKA-I (2.0mm)} & \textbf{IRAM/NIKA-I (2.0mm)} &  \textbf{IRAM/NIKA-I (2.0mm)} & \textbf{IRAM/NIKA-I (2.0mm)} \\
        & Jy (Total flux)  & Jy (Polarized flux) & P(\%) No-Sync Subtracted & P(\%) Sync Subtracted \\
		\hline
        \hline
        0                    &  $24.22 \pm 1.23$ & $8.83 \pm 0.07$ &  $11.104 \pm 1.012$ & $35.731 \pm 7.521$\\
		\hline
		\hline
	\end{tabular}
\end{table*}

\section{Dust estimation}
\label{sec:dust_estimation}
The dust mass and temperature from the dusty filamentary structures can be inferred via the analysis of the polarization fraction values. Following the considerations enumerated by \citet{Lazarian_2019ApJ...883..122L} about the silicate- and carbon-based grains polarization relation, and \citet{Chastenet_2022MNRAS.516.4229C} related to their prior analysis, we take into account that only the silicate-based grains larger than $0.1~\mu m$ align efficiently with the magnetic field and, by consequence, emit polarized radiation. Smaller silicate dust grains can be aligned to the magnetic field too; however, their polarization values are low, related to their low alignment efficiency. In comparison, the carbon-based grains' low polarization efficiency is related to their lack of alignment with the magnetic field, and they do not contribute to the polarized emission retrieved at 89 and 154~$\mathrm{\mu m}$.  

It is possible to constrain the dust quantity by the following estimations: The dust emission can be analyzed by the contribution of the silicate-based and carbon-based grains. Equation \ref{eq:mbb_dust} shows the MBB. 

\begin{equation}
    I_X (\lambda) = \kappa_{X} \frac{M_{X}}{D^2} B(\lambda, T).
    \label{eq:mbb_dust}
\end{equation}

Where $X$ represents a mixture of silicate-based + carbon-based dust grains, $M_{X}$ represents the total mass. We assume that the total mass is $M_{X} = M_{Sil} + M_{aC}$, where \textit{Sil} and \text{aC} are the mass from the silicate-based and carbon-based grains, respectively. Equation \ref{eq:mbb_sil} shows the equivalent expressions for the total ($I_{Sil}$) and polarization intensity ($I_{Sil, pol}$) estimation for the silicate-based dust grains. 

\begin{equation}
	\begin{matrix}
		I_{Sil} (\lambda) = \kappa_{Sil}\frac{M_{Sil}}{D^2}  B(\lambda, T_{Sil}). \ \ \ \ \ \\
		\\
		I_{Sil, pol} (\lambda) = \kappa_{Sil,pol}\frac{M_{Sil}}{D^2}  B(\lambda, T_{Sil}). \ \ \ 
	\end{matrix}    
    \label{eq:mbb_sil}
\end{equation}

Under the assumption that the polarization fraction estimation can be represented by Equation \ref{eq:pol_carbon}, the total emission is the combination of the silica (polarized and no-polarized) + carbon emissions. Equation \ref{eq:mbb_total} represents the $I_{dust}$ intensity. 

\begin{equation}
    p(\lambda) = \frac{I_{Si, pol}}{I_{aC} + I_{Sil}}.
    \label{eq:pol_carbon}
\end{equation}

\begin{equation}
    I_{dust} (\lambda) =\kappa_{aC}(\lambda)\frac{M_{aC}}{D^2} B(\lambda, T_{aC}) + \kappa_{Sil}(\lambda)\frac{M_{Sil}}{D^2} B(\lambda, T_{Sil}).
    \label{eq:mbb_total}
\end{equation}

We include a unique amorphous carbon material, following the considerations exposed by \citet{Jones_1_refId0,Jones_refId0, Jones_3_refId0} and the reported refractive indices from the optECS database \footnote{https://cdsarc.cds.unistra.fr/ftp/J/A+A/542/A98/}, with $\mathrm{E_g = 0.1~eV}$ and $\mathrm{\rho_{aC} = 1.6~g \ cm^{-3}}$. For the Silica material, we included the Amorphous $\mathrm{MgSiO_3}$, with $\mathrm{\rho_{Sil} = 2.5~g \ cm^{-3}}$. The silicate-based refractive indices were obtained from the \textsc{Jena} database \footnote{https://www2.astro.uni-jena.de/Laboratory/OCDB/}. 

We compute the mass absorption coefficient for each material, $\kappa_{sil,pol}$, $\kappa_{Sil}$, and $\kappa_{aC}$, using \textsc{CosTuuM} \footnote{https://github.com/SKIRT/CosTuuM}, an open source \textsc{c++} based \textsc{Python} library, \citep{costuum_2020AJ....160...55V} developed to calculate the optical characteristics of the dust. For the dust grains, we use the \citet{Mathis1977ApJ...217..425M} power-law size distribution ($\Omega(a) \propto a^{-3.5}$) for grains with radius within $\mathrm{0.1~\mu m\le a \le5~\mu m}$, and we shape the distribution to the `continuous distribution of ellipsoids' CDE2 model from \citet{Ossen_1992A&A...261..567O} and \citet{Draine_2021ApJ...910...47D}. 

We calculate the dust mass and temperature using a non-linear least-squares estimation to fit an MBB.  First, we calculate the silicate-type dust grains' masses and temperatures, and then we calculate the carbon-type dust grains' ones, using the previously derived silicate estimations and Equations \ref{eq:pol_carbon} and \ref{eq:mbb_total}. Related to the zenith angle $\mathrm{\theta_{z}}$ \citep{costuum_2020AJ....160...55V}, we estimate the dust masses and temperatures within $\mathrm{45^{\circ} \le \theta_{z} \le 90^{\circ}}$, and we reported our best. Table \ref{tab:dust_quantities} shows the results from the dust analysis.

\begin{figure*}
    \centering
    \includegraphics[width=\linewidth]{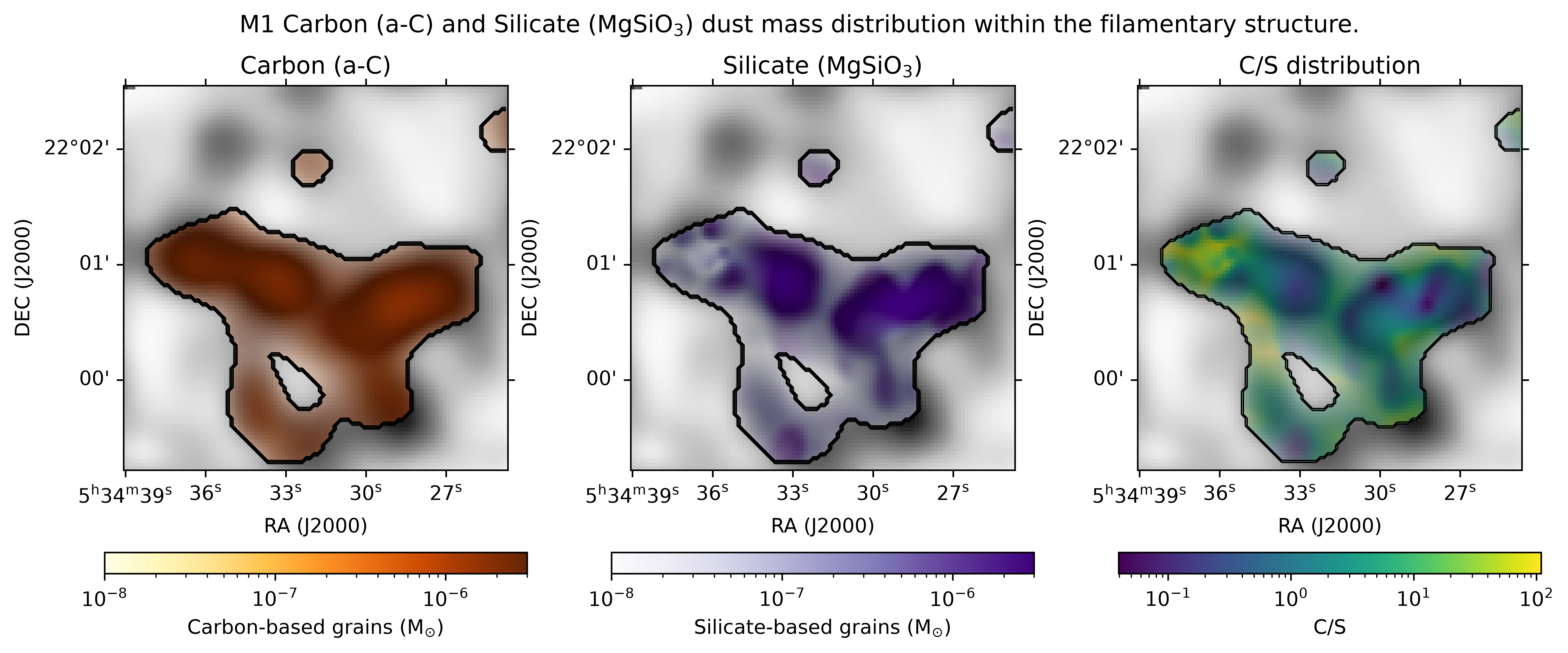}
    \caption{Estimated dust mass distribution related to the extended emission of the central dusty filamentary structures for Carbon (left) and Silica (middle) dust grain species, and the C/S distribution (right) within these structures. The values were calculated using the considerations exposed in Section \ref{sec:dust_estimation}. The black line delimits the analysis area related to Figures \ref{fig:sofia_dust} and \ref{fig:sofia2_dust}. The C/S distribution shows that the silica dust emission dominates only in a few locations on the filaments. Meanwhile, the Carbon dust is present in all the filamentary structures.}
    \label{fig:extended}
\end{figure*}

Under the assumption that it is possible to model the dust mass distribution over the filamentary extended emission structure, and following the considerations taken into account for the dust estimations within the photometric aperture regions, and the fact that we can resolve the dusty filamentary structures within the nebula due to the angular resolution, it is possible to assign a mass value for the extended emission morphology, where we can decompose the Silica from the Carbon mass grains. Figure \ref{fig:extended} shows the extended emission mass distribution, showing that the Carbon dust is predominant in all the filamentary structures; meanwhile, the Silica dust is agglomerated in a few regions of the filaments. 

\begin{table*}
    \centering
	\begin{tabular}{lccccc} 
		\hline
        \hline
		\textbf{Regions} & $\mathrm{T_{aC}} $ (Amorphous-Carbon) & $\mathrm{M_{aC}}$ (Amorphous-Carbon) & $\mathrm{T_{Sil}}$  ($\mathrm{MgSiO_3}$) & $\mathrm{M_{Sil}}$  ($\mathrm{MgSiO_3}$) & $\mathrm{M_{tot}}$ Silicate +  Carbon \\
        & K &$\mathrm{M_{\odot}}$& K &$\mathrm{M_{\odot}}$ &$\mathrm{M_{\odot}}$\\
		\hline
        \hline
        0    &$54.35 \pm 0.08$&  $0.00937$ & $64.99 \pm 0.09$ & $0.00366$ & $0.01303$ \\ 
		1    &$59.93 \pm 0.16$ &$0.00177$ &$102.57 \pm 0.44$ &$0.00031$ &$0.00207$\\
		2    &$66.12 \pm 0.17$ &$0.00155$ &$37.08 \pm 0.04$ &$0.00293$ &$0.00448$ \\
		3    &$54.19 \pm 0.28$ &$ 0.00084$ &$120.00 \pm 1.9$ &$0.00019$ &$0.00104$ \\
		4    &$61.28 \pm 0.32$ &$ 0.00049$ &$54.35 \pm 0.21$ &$0.00023$ &$0.00072$ \\
		\hline
        \hline  
         
    \end{tabular}
    \caption{Compilation of the dust mass estimates in this polarimetric analysis. The calculation of the dust mass follows the previous considerations, taking into account the contribution of the silicate-based and carbon-based grains, and the zenith angle orientation. The last column shows the total dust mass calculated within the regions.}
    \label{tab:dust_quantities}
\end{table*}

\section{Discussion.}
\label{sec:discusion}

\begin{figure*}
	\includegraphics[width=1.0\linewidth]{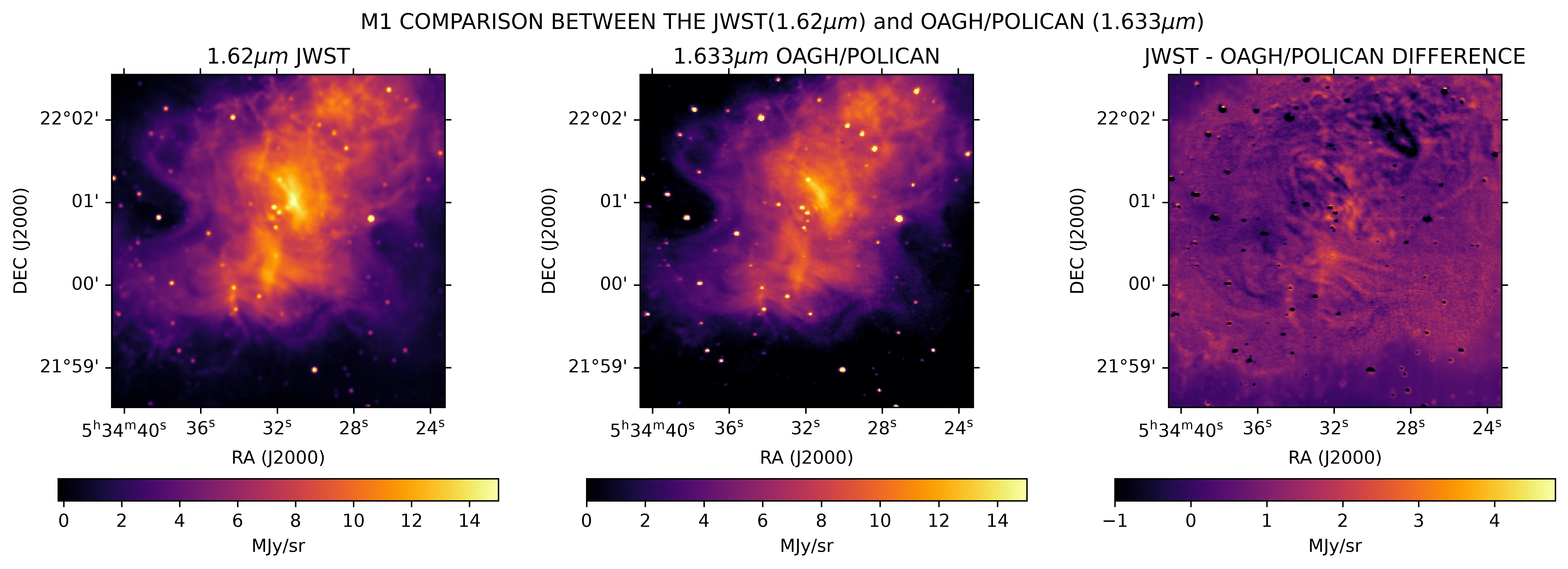}
    \includegraphics[width=1.0\linewidth]{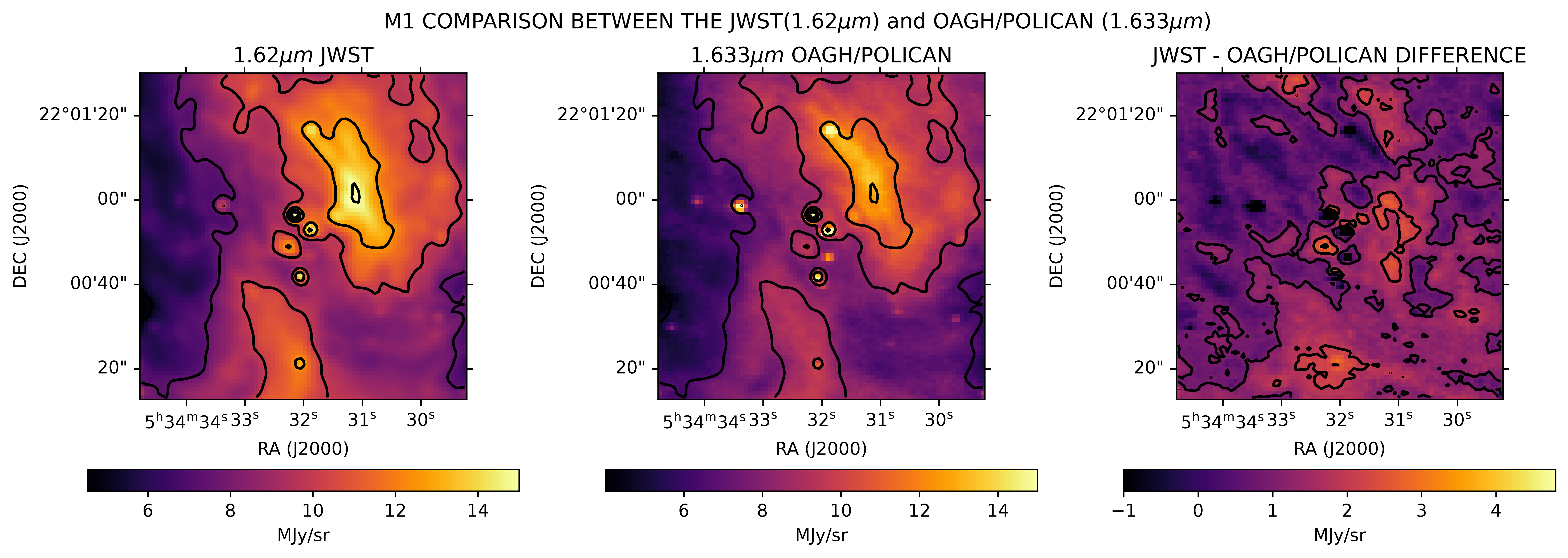}
   \caption{Comparison between the observational data obtained by the JWST NIRCam at F162M and OAGH/POLICAN. \textit{Top: } Full OAGH/POLICAN's FoV compared with the central JWST observational data. \textit{Bottom: } A closer view of the central PWN distribution, related to the regions where the pulsar has more influence on the synchrotron nebula behavior and structure. The differences between the images belong to the knots and the wisps. }
    \label{fig:jwst_polican_comparison}
\end{figure*}

\subsection{Synchrotron emission in the near-infrared}
The results obtained at H-band resemble the latest results obtained from near-infrared observations performed with the JWST. To perform an initial comparison between the two images, we convolved and regridded the JWST NIRCam F162M data to the OAGH/POLICAN's FWHM and pixel size. The residual highlighted the possible differences between the PWN related to the wisps and the expansion of the synchrotron nebula due to the evolution of the SNR. Figure \ref{fig:jwst_polican_comparison} shows the results obtained by this comparison and shows the differences near the pulsar location to highlight the effects related to the wisps' evolution. A better description of the wisps and knots evolution can be found in \citet{Temim_2024ApJ...968L..18T} and, with a polarimetric approximation, located in visible and $\mathrm{\gamma}$-ray wavebands in \citet{GASP_2016MNRAS.456.2974M}. 

\begin{figure*}
    \centering
	\includegraphics[width=\linewidth]{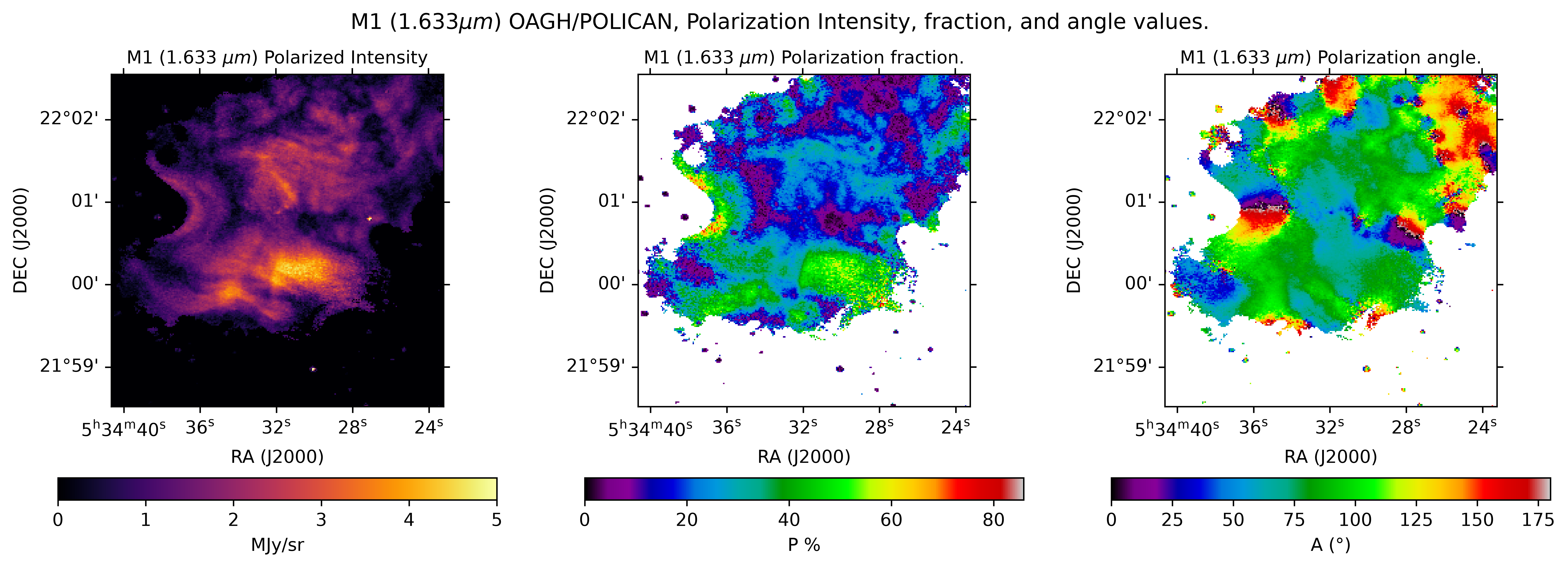}
   \caption{The Crab Nebula polarized intensity, polarization fraction, and angle value estimations. The empty regions in the polarization fraction and angle maps are related to a $\mathrm{\sigma_{q,u} > 10\%}$ cut for visualization purposes. }
    \label{fig:polican_polarization_data}
\end{figure*}

\begin{figure*}
    \includegraphics[width=\linewidth]{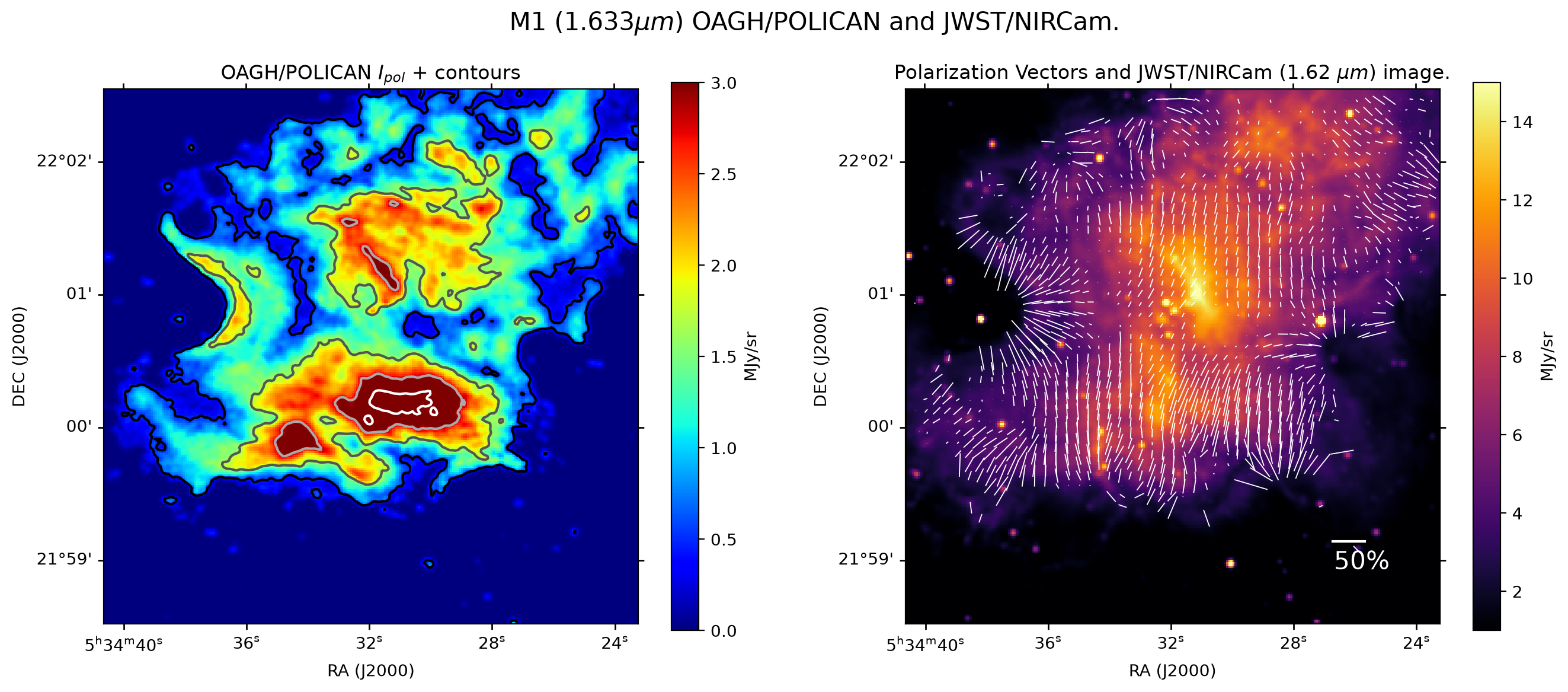}
   \caption{\textit{Left:} Polarization intensity and \textit{Right: } JWST/NIRCam total intensity with the polarization vectors overplotted. The polarization intensity contours show the extended emission hourglass structure, and the polarization vectors show the synchrotron bay structure. }
    \label{fig:jwst_polican_Ipol_Itotal}
\end{figure*}

Following the discussion enhanced by \citet{Temim_2024ApJ...968L..18T}, the synchrotron emission has an hourglass structure, which has been observed by \citet{Michel_1991ApJ...368..463M}, and the hypothesis points towards a possible conducting cage, formed by the filamentary structure around the PWN, causing the wind to expand outward between the dense filaments. The polarization fraction is primarily related to the synchrotron emission process, providing an important estimate of the polarization fraction values that can be found in a PWN, in a waveband predominantly dominated by synchrotron emission \citep{DeLooze_2019MNRAS.488..164D, Temim_spitzer_2006AJ....132.1610T, Temim_2012ApJ...753...72T,Temim_2024ApJ...968L..18T}. This estimation, along with the hourglass shape detected at the H-band in the polarized intensity emission, enclose the extension of the PWN and the bay structure. Looking at Figure \ref{fig:polican_polarization_data}, the region allocated at the southwest of the nebula presents the highest density of high-polarization fraction values (approximately 40-60\% polarization fraction). This region could be related to the interaction between the PWN and the filamentary structures, and to the jet and the torus orientation. For this hypothesis, SITELLE's results on the Crab Nebula's orientation provide an estimate of its 3D spatial distribution and orientation relative to Earth. The jet of the torus is oriented from the northwest to the southeast, and the most rapidly expanding lobes are located towards that orientation and are separated by $120^{\circ}$ \citep{Temim_2024ApJ...968L..18T, Sitelle_10.1093/mnras/staa4046}. The northwest lobe is nearly aligned with the pulsar torus, but not the southwest lobe. That misalignment can contribute to the high polarization values observed in that region and to the shape found in the polarization fraction and intensity maps. The data obtained via the OAGH/POLICAN observations show the same hourglass structure in the polarized intensity data. Figure \ref{fig:jwst_polican_Ipol_Itotal} shows a comparison between the observed extended emission by JWST, with the over-plotted contours related to the $\mathrm{I_{pol}}$ values from H-band observations, and the polarization vectors. 

\subsection{Grain species and dust distribution.}


The Stokes I map and polarization vectors are related to the dust emission after the synchrotron subtraction process. The new SOFIA/HAWC+ polarization maps maintain the previous polarization orientation, and the behavior is comparable to that reported by \citet{Chastenet_2022MNRAS.516.4229C}. Still, the resolution of our results is better, which means we can resolve the three filamentary structures within the nebula. Previous results from \citet{Chastenet_2022MNRAS.516.4229C} analysis, and considerations taken into account by \citet{Lazarian_2019ApJ...883..122L} have shown that the best candidate for the polarimetric emission, potentially aligned with the magnetic field, is silicate dust grains. In our analysis, we chose the $\mathrm{MgSiO_3}$ silica dust type species, and the polarization fraction within the region 0 is $5.679 \pm 0.234$ for 89~$\mathrm{\mu m}$ and $10.606 \pm 0.132$ for 154~$\mathrm{\mu m}$, respectively. The total dust mass estimate is 0.0130 $\mathrm{M_{\odot}}$ (silicate+carbon dust masses), which represents $\sim 33.4\%$ of the inferred dust within the extended structure of the Nebula, that is 0.039 $\mathrm{M_{\odot}}$ \citep{DeLooze_2019MNRAS.488..164D}. The temperatures rises to $54.35 \pm 0.08$, $59.93 \pm 0.16$, $66.12 \pm 0.17$, $54.19 \pm 0.28$ and $61.28 \pm 0.32$ K for carbon-type dust grains, and $64.99 \pm 0.09$, $102.57 \pm 0.44$, $37.08 \pm 0.04$, $120.0 \pm 1.9$, and $54.35 \pm 0.21$ K for silicate-type dust grains for the regions 0, 1, 2, 3, and 4, respectively. This indicates that the silica dust emission could be warmer than the previously derived results \citep{Chastenet_2022MNRAS.516.4229C, DeLooze_2019MNRAS.488..164D}, but the regions with the highest temperatures have the lowest masses, which could be correlated with the temperature and density distribution hypothesis, enumerated by \citet{Temim_2024ApJ...968L..18T}, where the most massive filamentary structures have low temperatures because of a shielding of dust within dense filaments effect, in comparison with the less massive structures, that have high temperature values, caused by a poor shielding effect. The carbon-type dust grain masses are higher than the silicate-type, indicating that the Nebula is carbon-rich, and the estimated temperature seems to be quite stable, going from $54.19 \pm 0.28$ to $66.12 \pm 0.17$ K. 

\begin{figure*}
    \includegraphics[width=0.8\linewidth]{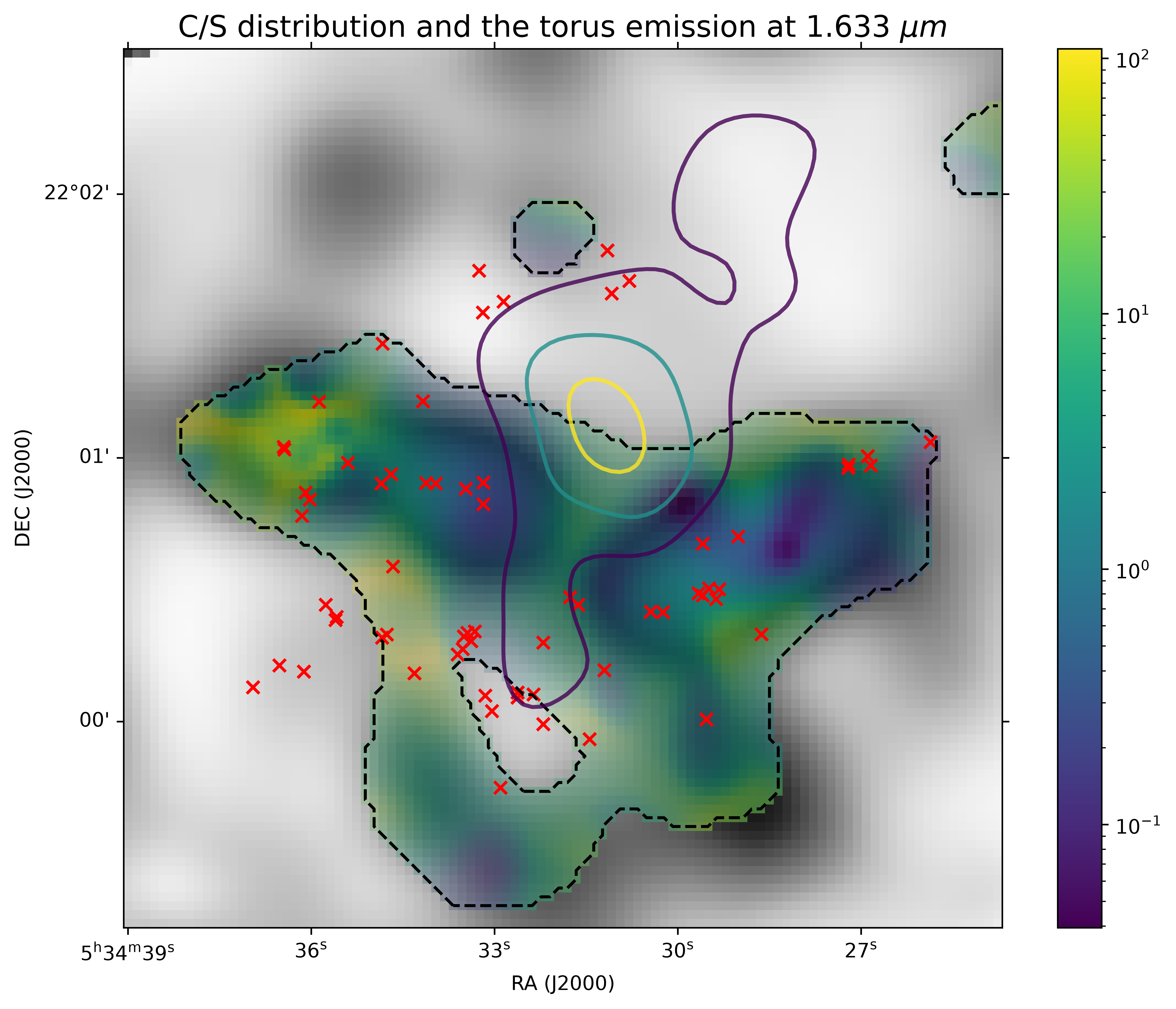}
   \caption{The C/S distribution, the dusty globules, and the torus emission. The image of the C/S distribution is overlaid with contours of the torus emission at 1.633~$\mathrm{\mu m}$, with the dusty globules indicated in red crosses. The spatial distribution of the dusty globules is consistent with the expanding PWN exerting pressure, including magnetic pressure, on the supernova ejecta, compressing the regions where dust forms.}

\label{fig:all_final}
\end{figure*}

Our analysis goes further and shows the extended emission distribution within the nebula of carbon- and silica-based dust grains, and shows that both grain species are present within the nebula. The carbon distribution dominates, and the silica distribution seems to be enclosed in some regions of the filamentary structures of the nebula. Even though the Nebula is carbon-rich, there are some regions of it where the silica-based dust is predominant. Figure \ref{fig:all_final} shows the spatial distribution of the C/S, the torus emission from the $\mathrm{1.633~\mu m}$ data, and the dusty globules' distribution, retrieved from \citet{Dusty_globules_2017A&A...599A.110G}. The interaction between the filamentary structures and the C/S regions with the torus southern jet shows a correlation that could be related to the silicate dust mass estimation over the filaments; the closer the jet is, the smaller the C/S is; the further it is, the bigger the C/S is. This correlation could be related too with the silicate dust grains temperature and mass distribution; the higher the temperature is, the lower the mass and the bigger the C/S are; the lower the temperature is, the higher the mass and the smaller the C/S are, produced by the shielding effect. The spatial distribution of the dusty globules is consistent with the expanding PWN exerting pressure, including magnetic pressure, on the supernova ejecta, compressing the regions where dust forms, and they are located within the regions where the C/S values are, predominantly, above unity, which means that possibly the globules are carbon-rich, or a mixture of silicate and carbon types \citep{Dusty_globules_2017A&A...599A.110G}. These characteristics of the nebula could be related to the Rayleigh-Taylor instabilities. 

\begin{figure*}
    
    \includegraphics[width=0.8\linewidth]{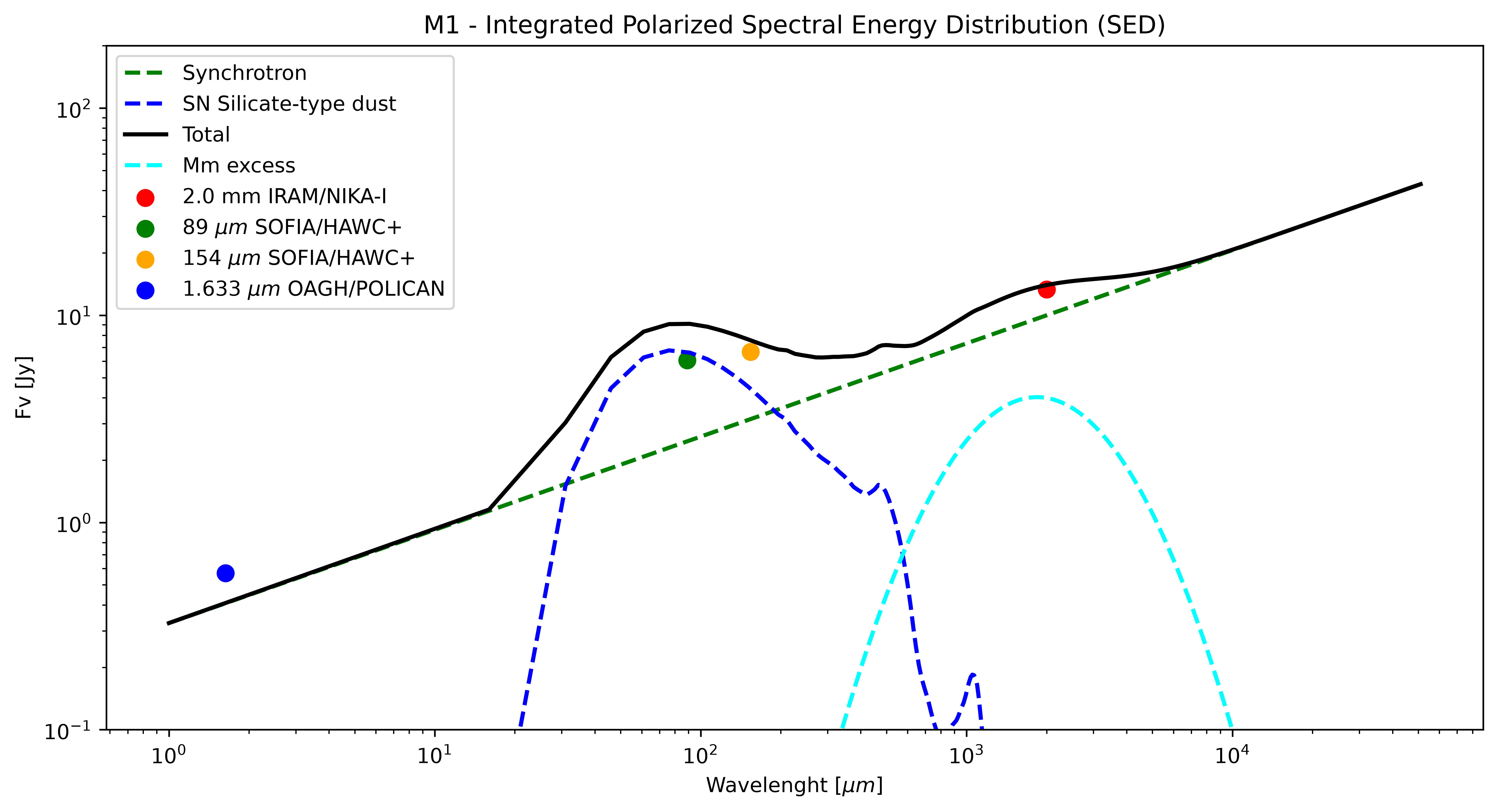}
   \caption{Polarized flux density SED estimation using the four datasets and the dust model described in Section \ref{sec:dust_estimation}. The polarization fluxes presented here are those reported in Table \ref{tab:polfluxes}, and describe how the SED looks with all the contributions of the synchrotron, the silicate-type dust, and the millimeter excess emissions.}

\label{fig:pol_sed}
\end{figure*}

Figure \ref{fig:pol_sed} shows an initially modeled proposed SED related to the polarized intensity calculated from the four datasets, the MBB of the dust mass estimation, and the inferred millimeter excess emission. The emission at 89~$\mathrm{\mu m}$ looks smaller than the proposed model, but we infer that this could possibly be caused by a depolarization effect by the dust and the synchrotron polarization contributions. However, future analysis of these observational data could provide better estimates and constrain the millimeter excess emission model, or a synchrotron emission model, and its polarimetric fraction, which can give clues on the physical process prevailing in the central region of the Crab Nebula.

\subsection{Emission at millimeter wavebands}
\label{subsec:mm_emission}
At millimetre wavebands, there is an excess emission that does not follow the synchrotron power-law distribution. \citet{DeLooze_2019MNRAS.488..164D} performed a total-flux analysis of it and shown residual maps for 1.3 mm and 2.0 mm, observed by IRAM, and 3.3 mm, by the Green Bank Telescope observations. They shown that the millimeter excess emission is allocated in the central region of the Nebula, near the torus. The synchrotron subtraction procedure results expose the same spatial region retrieved by \citet{DeLooze_2019MNRAS.488..164D}, with the polarization vectors overplotted, exposing the behavior of the polarization within the central regions. The millimeter excess flux density is $24.22 \pm 1.23$ Jy, which represents the $\sim$ 20 \% of the total flux at 2.0mm ($121.38 \pm 0.011$) Jy, and the polarized flux is $8.83 \pm 0.07$ Jy. According to \citet{DeLooze_2019MNRAS.488..164D}, the millimeter excess emission can be attributed to a different population of synchrotron particles.  


The two components could be differentiated because of their emission wavelengths, spatial distribution, and synchrotron spectral index, related to their $\mathrm{\lambda_{break}}$ value. The first component is preferentially located within the inner regions of the PWN and could be related to the torus and the jet emission, and the acceleration at the equatorial part of the PWN. Its emission dominates the infrared and submillimeter wavelengths, and its emitting particles are in a fast cooling regime, related to high-energy processes \citep{Luo_2020ApJ...896..147L, Lyiutkinov_2019MNRAS.489.2403L, Dirson_Horns_2023A&A...671A..67D}. The inner regions described by the first component have a flatter spectral index ($\sim 0.35$), while at the borders of the nebula, the spectral index turns steeper ($\sim 0.5$) \citep{DeLooze_2019MNRAS.488..164D}. The second population is related to the magnetized turbulence in the bulk of the Crab Nebula, and its distribution is more extended than the first component. Its emission is predominantly allocated to the radio bands, and its emitting particles belong to a slow cooling regime \citep{Luo_2020ApJ...896..147L, Lyiutkinov_2019MNRAS.489.2403L, Dirson_Horns_2023A&A...671A..67D}. This means that their spectral index is steeper ($\ge 0.5)$ in some regions \citep{DeLooze_2019MNRAS.488..164D}.  
	
The synchrotron power-law emission, described in subsection \ref{subsec:model_sed}, is related predominantly to the first component, and the analysis performed over millimeter wavebands allows us to separate it from the second emission. This causes the synchrotron spectral index values to rise from $\sim 0.35$ to $\sim 0.5$ in the inner regions, allowing us to isolate the second component (the radio component) from the first (the infrared component). With the polarimetric analysis, we can recover the polarization behavior of the second synchrotron population in the inner regions of the torus. 

In the scenario of \citet{Blondin_2017}, Rayleigh-Taylor instabilities form filaments and fragment the ejecta shell. The resulting gaps in the filamentary cage define evacuated channels through which the shocked pulsar wind can expand preferentially. This process can favor a spatially nonuniform synchrotron nebula, consistent with the central millimeter component reported by \citet{Bandiera} and the flatter synchrotron spectrum of the inner PWN reported by \citet{Temim_2024ApJ...968L..18T} in the Crab Nebula.

\begin{figure*}
    \centering
    \includegraphics[width=\linewidth]{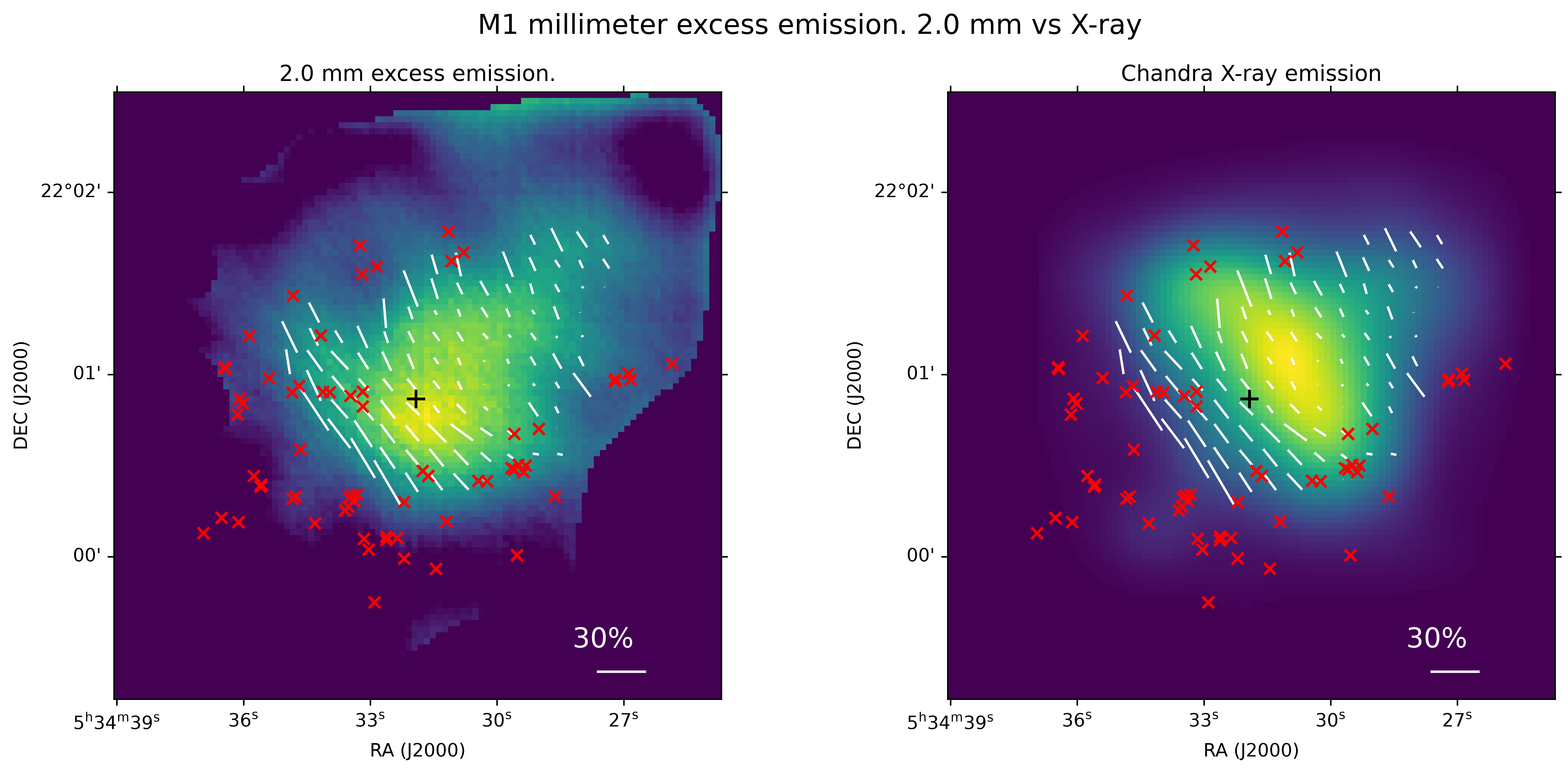}
    \caption{\textit{Left:} Millimeter excess total intensity and \textit{Right: } Chandra X-ray total intensity with the polarization vectors overplotted. The polarization vectors highlight the torus structure in both cases, and the dusty globules are plotted with the scattered red x-markers. The dusty globules and the polarization fraction distribution seem to delimit the inner structure of the Nebula. }
    \label{fig:chandra_}
\end{figure*}



The IRAM/NIKA-I subtracted data mimic the inner structure of the nebula, the region related to the pulsar emission in X-rays observed by the Chandra space telescope. Figure \ref{fig:chandra_} shows a comparison between the millimeter excess emission and the X-ray emission. The polarization vectors are distributed all along the pulsar and the torus structure, and the dusty globules' locations are represented by scattered circles \citep{Dusty_globules_2017A&A...599A.110G}. The polarization orientation behavior resembles the results retrieved from IXPE \citep{IXPE_2023NatAs...7..602B} where the polarimetric X-ray data describes the torus magnetic field orientation. This distribution shows that the main polarimetric data of the millimeter excess emission can be related to the synchrotron emission near the pulsar and, spatially, over the torus. The polarization vectors seem to resemble the torus structure, and the dusty globules' distribution is consistent with the expanding PWN exerting pressure on the supernova ejecta. This fact supports the hypothesis that a global spectral index cannot describe the entire synchrotron emission at millimeter wavebands, which necessitates the existence of a broken power-law synchrotron emission law, and that the two synchrotron populations can be described by the extended emission features; the inner regions represent one population, different from the outer. We conclude that the polarimetric values related to the millimeter excess emission are caused by the torus emission, and the possible interaction between the two particle populations and, for the nature of our observations, the dusty filamentary structures allocate the most of the nebula dust mass, which is consistent with the JWST observational data at mid-infrared developed by \citet{Temim_2012ApJ...753...72T, Temim_2024ApJ...968L..18T}. 

\section{Conclusions}
\label{sec:conclusions}

We have performed a polarimetric study of the Crab Nebula polarimetric emission using the OAGH/POLICAN $\mathrm{1.633~\mu m}$ data, dominated by synchrotron; SOFIA/HAWC+ $\mathrm{89~\mu m}$ and $\mathrm{154~\mu m}$ data, dominated by dust emission; and IRAM/NIKA-I 2.0 mm data, dominated by synchrotron with millimeter excess emission processes. The data were properly prepared to apply a multi-wavelength analysis, and we performed a polarimetric analysis of multiple regions related to the dusty filamentary structures observed at $\mathrm{89~\mu m}$ and $\mathrm{154~\mu m}$, and the extended emission polarimetric information of those structures. To perform the synchrotron estimation and subtraction processes, the JWST/NIRCam and the OAGH/POLICAN Fe II-Si I data provide a valuable opportunity to explore the latest information related to the PWN, and to estimate and subtract properly the Fe II and Si I line emissions from the main data. We subtrated the stellar sources and the filamentary line emissions, and the synchrotron spectral index map was estimated using the F162M and F480M NIRCam filters; then the synchrotron maps were generated, convolved, and realigned with the OAGH/POLICAN, SOFIA/HAWC+, and IRAM/NIKA-I maps. The synchrotron emission was then subtracted, and using the OAGH/POLICAN H-band data as a template, the polarimetric information related to the PWN's synchrotron emission was corrected to clean the mid-infrared and millimeter data of synchrotron polarization influence, allowing an analysis of the polarization estimation related to the dust structures at mid-infrared and the millimeter excess emission, observed by SOFIA/HAWC+ and IRAM/NIKA-I, respectively.

While the mid-infrared emission follows the previous results, with a better resolution that allows for constraining the filamentary structures spatially south of the pulsar, the millimeter excess emission residual polarimetric results resemble the shape of the X-ray Crab Nebula results. We compare the spatial distribution obtained for the millimeter residual, the X-ray Chandra observational data, and the polarimetric results, which coincide with the inner regions of the pulsar wisps structures. Also, we compare our data with the dusty globules' positions and the filamentary structures.

{With the previous analysis and considerations taken into account, the results and conclusions are the following:}

\begin{enumerate}
    \item {The OAGH/POLICAN H-band observational data show consistency with the JWST/NIRCam at F162M. The PWN extended emission is recovered with both experiments and gives a potential estimate for the study of the knots and the wisps structures located near the pulsar, close to the torus. We present a new polarization fraction map in the near-infrared waveband. This map, in combination with the JWST results, retrieves the spatial distribution of the bays, shows the extended polarization intensity structure, and shows a correlation between the behavior of the polarization fraction and angle near the bays.}

    \item {The results of the analysis show consistency with the previous analysis performed on the filamentary structures with better spatial resolution, enough to resolve the three filamentary structures. The extended polarization fraction estimation rises to $\sim 50\%$ for 89~$\mathrm{\mu m}$ and $\sim 30\%$ for  154~$\mathrm{\mu m}$. The total dust mass estimation is 0.0130 $\mathrm{M_{\odot}}$ ($\sim$33.4\% of the dust mass inferred for the extended structure of the Nebula by \citet{DeLooze_2019MNRAS.488..164D}). The Silica dust emission in our results is warmer than reported in previous analyses, going from $37.08 \pm 0.04$ to $120 \pm 1.9$ K in some regions. Meanwhile, the estimated temperature for the Carbon dust emission seems to be quite stable, going from $54.19 \pm 0.28$ to $66.12 \pm 0.0.17$ K. The carbon-type dust grain masses are higher than the silicate-type, indicating that the Nebula is carbon-rich. However, we presented an spatial distribution analysis of the dust mass estimation related to the Carbon- and Silica- based type dust grains, and the C/S map gives an estimation of the dust populations within the central filamentary structures. The distribution shows C/S values below unity for regions near the southern jet of the torus, indicating silicate-rich regions. These results show a spatial correlation between the inferred temperature and dust mass distribution, and the C/S values; the higher the temperature is, the lower the dust mass and the higher the C/S values are; the lower the temperature is, the higher the dust mass and the lower the C/S values are. This could be correlated with a shielding effect of dust, where the cooler dust is located within the most massive filamentary structures. Meanwhile, the warmer dust is located within the less massive ones. The dusty globules' distribution coincides with the filamentary structures, and it is consistent with the expanding PWN exerting pressure, which compresses the regions where the dust forms. }
    
    \item  {Finally, the millimeter excess emission was obtained by subtracting the estimated synchrotron emission, and the polarimetric information was recovered, exposing a possible relation between the millimeter excess and the emission of the torus and the jets. The millimeter excess flux density is $24.22 \pm 1.23$ Jy, which represents $ \sim 20\%$ of the total flux at 2.0~mm ($121.38 \pm 0.011$) Jy, and the polarized flux is $8.83 \pm 0.07$ Jy. This millimeter excess emission flux could be produced by the spatial change of the spectral index in the near regions of the torus, related to the emission of two synchrotron-emitting populations. The first population is related to infrared wavelengths, and the second to radio emission. The change within the 2.0 mm band can be explained by the change in the spectral index, from $\sim 0.35$ in the center, near the pulsar, to $\sim 0.5$, related to the separation of the two synchrotron populations performed when we subtract the synchrotron-modeled map from the millimeter data. The power-law synchrotron emission can explain the behavior of the observations at infrared wavelengths, where the first synchrotron component dominates, and it is useful to remove this from the 2.0 mm data, leaving only the second component emission and spatial distribution. However, further observations are necessary to compare the emission model with the radio synchrotron emission. We compared the synchrotron-subtracted extended emission at 2.0~mm with the Chandra X-ray data, which contain information about the extension of the torus and the jets, and with the dusty globules' distribution. Their position relative to the inner emission retrieved at X-ray and 2.0 mm bands is consistent with the magnetic exerting pressure of the PWN to the supernova ejecta, which compress the regions where the dust forms.}
\end{enumerate}

\section*{Acknowledgements}

We express our special thanks to all of the reviewers and people that contributes in this work, especially to Giles Novak for their advice and revision. Also, we express special thanks to the NIKA2 Editorial Board for agreeing to share the NIKA polarization maps of M1 detected at 150 GHz. We would like to thank the INAOE and SECIHTI for their support to the student A. García-Pérez (CVU 1080875), and for the use of Mixtli, one of the computational infrastructures. We express our special thanks to the OAGH and its workers, the observational assistants, and the engineers for their support in the observational seasons. 

\section*{Data Availability}

The SOFIA/HAWC+ observations presented here are available through the SOFIA Science Archive on the IRSA website. JWST observations are available through the Canadian Astronomical Data Center (CADC) and the STSCI MAST websites. The OAGH and IRAM maps are available upon request to the first author and the NIKA2 Editorial Board, respectively. 
 



\bibliographystyle{mnras}
\bibliography{example} 








\bsp	
\label{lastpage}
\end{document}